\documentclass[aps,prl,reprint,superscriptaddress,longbibliography,floatfix]{revtex4-2}
\usepackage{amsmath,amssymb,bm,graphicx}
\usepackage[colorlinks=true,allcolors=blue]{hyperref}
\hypersetup{pdfauthor={Zi-Hao Liu and Mei Huang},
  pdftitle={Color Randomization Makes Heavy-Quark Spin Relaxation Perturbative}}

\begin{document}

\title{Color Randomization Makes Heavy-Quark Spin Relaxation Perturbative}

\author{Zi-Hao Liu}
\email[Contact author: ]{zihaomology@gmail.com}
\affiliation{School of Physical Sciences, University of Chinese Academy of Sciences, Beijing 101408, China}
\author{Mei Huang}
\email[Contact author: ]{huangmei@ucas.ac.cn}
\affiliation{School of Nuclear Science and Technology, University of Chinese Academy of Sciences, Beijing 101408, China}
\date{\today}

\begin{abstract}
Static magnetic fields in a quark-gluon plasma have no perturbative screening mass. We show that the spin relaxation rate of a heavy quark at rest is nevertheless perturbatively calculable at leading order. Debye-screened Coulomb scattering randomizes the adjoint color carried between chromomagnetic insertions before the field decays. At weak coupling $g$ and temperature $T$, this cuts off the infrared logarithm at $q_c\sim g^{4/3}T\gg g^2T$. We calculate the constant accompanying $(4/3)\ln(1/g)$ and test the predicted color dependence in real-time classical SU(2) simulations.
\end{abstract}

\maketitle

\emph{Introduction.---}A heavy quark in a quark-gluon plasma can retain its spin polarization long after its momentum has equilibrated~\cite{HHKSY22}. Debye screening limits the range of the chromoelectric forces that govern the leading momentum diffusion coefficient $\kappa_E$~\cite{MT05,CST06,CLM09,CHM08,CHM08b}. The chromomagnetic fields that drive spin relaxation~\cite{HHKSY22} have no perturbative static screening mass~\cite{Linde80}. Does heavy-quark spin relaxation therefore depend on nonperturbative magnetic physics already at leading order?

The answer depends on how long a magnetic fluctuation drives coherent spin precession. Because the spin couples to the field projected onto the quark's color, scattering that randomizes this color can change the torque long before the field decays. This mechanism shortens force correlations for fast partons in a prescribed turbulent field~\cite{Zak23}. In equilibrium, however, the same thermal partons scatter off the heavy quark and sustain the magnetic field. A common rotation of the quark and the field in color space would leave the torque unchanged.

To quantify the relative rotation, we consider a dilute heavy quark of mass $m_Q$ in an equilibrium SU($N_c$) plasma at temperature $T\ll m_Q$, weak coupling $g$, and zero chemical potential. For a quark at rest the leading-order (LO) spin relaxation rate is $\kappa_B/m_Q^2$~\cite{SM}. The chromomagnetic coefficient $\kappa_B$ also enters momentum diffusion at relative order $T/m_Q$~\cite{BL20}. Lattice QCD calculations infer $\kappa_B$ from Euclidean data~\cite{BDL22,BLMP23,HotQCD23b,ACKMS24,Bollweg25}. In real time, $\kappa_B$ is the zero-frequency limit of the symmetrized correlator
\begin{equation}\label{eq:kB}
\begin{gathered}
\kappa_B=\frac{g^2}{3N_c}\int\!dt\,\operatorname{Re}
\big\langle\operatorname{tr}\!\left[U_t^\dagger B_i(t) U_{t,0} B_i(0) U_0\right]\big\rangle .
\end{gathered}
\end{equation}
Here $U_{t,t'}$ transports color from $t'$ to $t$ at the quark position, where we evaluate the chromomagnetic field $B_i$, and $U_t=U_{t,-\infty}$. We use natural units, integrate over all real times, trace over fundamental colors, and sum over $i=1,2,3$.

At order $g^4$ the integrand in~\eqref{eq:kB} falls only as $1/|t|$, giving a logarithmic infrared divergence~\cite{BL20}. Cutting off the momentum integral at the magnetic scale $g^2T$~\cite{BL20} would give $2\ln(1/g)$ and leave the constant under the logarithm sensitive to nonperturbative physics. For a thermal quark at fixed large $m_Q/T$, the leading nonrelativistic calculation instead gives $\ln(1/g)$~\cite{HHKSY22}.

\begin{figure}[!b]
\includegraphics{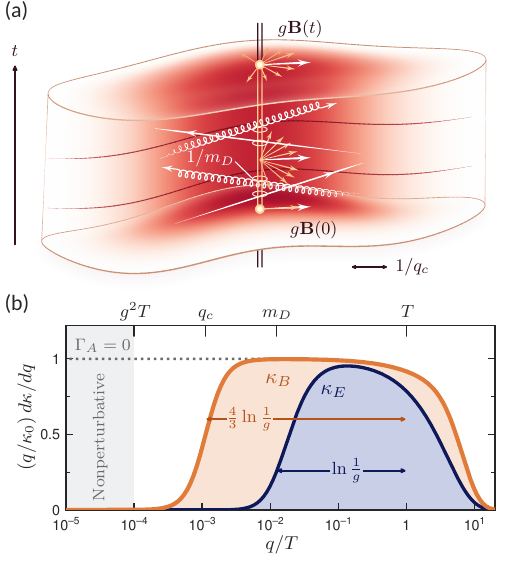}
\caption{(a) In QCD, thermal quarks and gluons within $1/m_D$ randomize the octet color (gold arrows) while the slow magnetic field (waves) retains its color orientation (white arrows). (b) Contributions to $\kappa_B$ and $\kappa_E$ per logarithmic interval in $q$, in units of $\kappa_0$, for $g=0.01$ and $N_c=N_f=3$. The dotted line omits color relaxation. Arrows indicate the logarithms in~\eqref{eq:numbers}.}\label{fig:mechanism}
\end{figure}

To determine what cuts off the static correlator, we follow the color carried by the forward and backward Wilson lines in~\eqref{eq:kB}. In the soft limit they form a singlet outside the magnetic insertions and carry adjoint color between them [Fig.~\ref{fig:mechanism}(a)]. We average over fast electric fluctuations in a slowly varying magnetic background. At zero frequency the screening charge carries no current and the symmetrized charge-current spectrum vanishes. We find that Debye-screened Coulomb scattering randomizes the adjoint color relative to the field. The rate equals that of a static adjoint source in Coulomb gauge, $\Gamma_A=g^2N_cT/(8\pi)$~\cite{Aka15,BE18}.

For a collisionless magnetic mode of wave number $q$ well below the Debye mass $m_D\sim gT$, the Landau damping rate $\gamma_q=4q^3/(\pi m_D^2)$ equals $\Gamma_A$ at
\begin{equation}\label{eq:qc}
\begin{gathered}
q_c=\left(\frac{\pi m_D^2\Gamma_A}{4}\right)^{1/3}\sim g^{4/3}T .
\end{gathered}
\end{equation}
Below $q_c$ the quark loses color coherence before the field decays, leaving $(4/3)\ln(1/g)$ from $q_c<q<T$ [Fig.~\ref{fig:mechanism}(b)]. The hierarchy $g^2T\ll q_c\ll m_D$ allows us to calculate the LO constant by perturbative matching to hard scattering. For thermal speeds $\sqrt{T/m_Q}\gg v_c=\Gamma_A/q_c$, the quark travels farther than $1/q_c$ before its color relaxes and we recover the thermal logarithm. In real-time classical SU(2) simulations we test the predicted decay by varying the color representation and position of the source.

\emph{Magnetic correlations at long times.---}At frequencies $|\omega|\ll T$, both branches of the time contour see the same classical soft fields at LO~\cite{CHM08b}. The Wilson lines outside the insertions cancel, leaving adjoint transport of $B_i=B_i^at^a$ between them. With fundamental generators normalized by $\operatorname{tr}(t^at^b)=\delta^{ab}/2$, we obtain
\begin{equation}\label{eq:G}
\begin{gathered}
\kappa_B^{\mathrm{soft}}=\frac{g^2}{6N_c}\int\!dt\,G(t),\\
G(t)=\langle B_i^a(t)U_A^{ab}(t,0)B_i^b(0)\rangle ,
\end{gathered}
\end{equation}
where $U_A$ is the adjoint Wilson line and $a,b=1,\ldots,N_c^2-1$ are color indices. We separate soft and hard momentum transfers at $m_D\ll q_*\ll T$.

To isolate the field dynamics we first omit $U_A$ in Coulomb gauge. For $|\omega|\ll q$, the hard thermal loop (HTL) approximation gives a transverse conductivity $\sigma_q=\pi m_D^2/(4q)$~\cite{BI02}, with $m_D^2=g^2T^2(N_c/3+N_f/6)$ for $N_f$ massless flavors. At $q\ll m_D$ these modes are overdamped, with $\gamma_q=q^2/\sigma_q$. Each polarization and color contributes a magnetic variance $T$ by equipartition, giving for $t\gg1/m_D$
\begin{equation}\label{eq:G0}
\begin{gathered}
G_0(t)=2(N_c^2-1)T\int_{\mathbf q}e^{-\gamma_qt}
=\frac{(N_c^2-1)m_D^2T}{12\pi t},
\end{gathered}
\end{equation}
where $\int_{\mathbf q}=\int d^3q/(2\pi)^3$. The dominant wave number decreases as $(m_D^2/t)^{1/3}$, so the $1/t$ tail gives a logarithm in momentum. Its coefficient is $\kappa_0=g^2C_Fm_D^2T/(6\pi)$ with $C_F=(N_c^2-1)/(2N_c)$.

On these time scales the Coulomb-gauge potential $A_0$ on the static line acts as white noise dominated by momenta $k\sim m_D$. Time ordering restricts the relative time integral to positive times, giving the rate~\cite{LPRT07,BGPV08}
\begin{equation}\label{eq:GammaA}
\begin{gathered}
\Gamma_A=\frac{g^2 N_c}{2}\int_{\mathbf k}
\frac{\pi m_D^2T}{k(k^2+m_D^2)^2}
=\frac{g^2N_cT}{8\pi}.
\end{gathered}
\end{equation}
Each exchange contributes a factor of order $\Gamma_A/\gamma_q$ over one magnetic lifetime. At $q\sim q_c$ all orders contribute, and their sum gives $\langle U_A^{ab}(t,0)\rangle=\delta^{ab}e^{-\Gamma_A t}$ for $t>0$.

\emph{Relative color rotation.---}The mean of an open Wilson line is gauge dependent. In temporal gauge $A_0=0$, $U_A=1$ and $G(t)$ in~\eqref{eq:G} is the autocorrelation of $F_i=Q^aB_i^a(\mathbf 0)$ for a constant auxiliary color vector $Q$ sampled independently with $\langle Q^aQ^b\rangle=\delta^{ab}$. Using the covariant derivative $\mathbf D$, we decompose $\partial_t\mathbf A=-\mathbf E=\mathbf D\varphi-\mathbf E_T$ with $\varphi=(-\mathbf D^2)^{-1}\mathbf D\cdot\mathbf E$ and $\mathbf D\cdot\mathbf E_T=0$. The displacement $\mathbf D\varphi\,dt$ generates a gauge transformation of the spatial field and leaves its singlets invariant~\cite{ASY99b}. On $F_i$ it acts as a rotation of $Q$ at fixed field,
\begin{equation}\label{eq:split}
\begin{gathered}
\frac{dF_i}{dt}=g\varphi^a(\mathbf 0)\mathcal J^a F_i
-\int d^3x\,\mathbf E_T\cdot\frac{\delta F_i}{\delta\mathbf A},
\end{gathered}
\end{equation}
where $\mathcal J^a=f^{abc}Q^b\partial/\partial Q^c$ generates color rotations and $f^{abc}$ are the structure constants.

Covariantly smoothing both insertions over a radius $1/k_*$ preserves the local rotation by $\varphi(\mathbf 0)$. We take $k_*=(q_c^3m_D)^{1/4}$, so $q_c\ll k_*\ll m_D$. In a static magnetic background the zero-frequency HTL response to $-\mathbf D\varphi$ is isotropic in parton velocity and carries screening charge but no current. At zero chemical potential, time reversal combined with charge conjugation preserves the background and current but reverses the charge. The symmetrized charge-current spectrum therefore vanishes at zero frequency~\cite{SM}.

A single exchange at $k\sim m_D$ cannot connect two magnetic modes at $q\sim q_c$. At linear order the potential above $k_*$ and the transverse current driving these modes have disjoint momentum support. Since $\gamma_{k_*}\ll q_c$, we can average both over a common interval $q_c^{-1}\ll\Delta t\ll\gamma_{k_*}^{-1}$ while the slow field barely changes. At this order the fast transverse term in~\eqref{eq:split} integrates to a bounded endpoint difference, whereas the mean squared rotation grows linearly with $\Delta t$~\cite{SM}.

The increments of the fast rotation and the slow field are thus uncorrelated and, to leading order, jointly Gaussian. Averaging the fast rotations gives the color diffusion generator $(\Gamma_>/N_c)\mathcal J^a\mathcal J^a$, with $\Gamma_>=\Gamma_A m_D^2/(m_D^2+k_*^2)$ from~\eqref{eq:GammaA}. The probe evolves linearly without affecting the plasma, so the remaining generator $\mathcal L$ preserves functions linear in $Q$. On this subspace $\mathcal J^a\mathcal J^a=-N_c$, so the two generators commute. The smoothed correlator $G_<(t)$ therefore factorizes to leading order in the scale separation,
\begin{equation}\label{eq:factor}
\begin{gathered}
G_{<}(t)=e^{-\Gamma_>t}\langle F_i\,e^{\mathcal L t}F_i\rangle,\quad t>0,\\
|G_{<}(t)|\le e^{-\Gamma_>t}\langle F_i F_i\rangle .
\end{gathered}
\end{equation}
Stationarity of the remaining evolution and the Cauchy--Schwarz inequality give the bound.

The potential below $k_*$ contributes only a fraction $k_*^2/(m_D^2+k_*^2)$ of~\eqref{eq:GammaA}. Positivity of the covariance then bounds its cross term with the current at $q\sim q_c$ by $O(\Gamma_A k_*/m_D)$. The mean squared rotation per Debye correlation time is $O(g)$, suppressing higher cumulants. For one exchange the Ward identity cancels gauge-dependent rotations of the line and field~\cite{SM}.

At $q\sim q_c$ collisions and magnetic self-interactions are suppressed by $g^2T/q_c$ up to logarithms~\cite{Bodeker98,ASY99a,BMR00}. As $q_c/k_*,k_*/m_D\to0$, $\Gamma_>\to\Gamma_A$ and the remaining correlator in~\eqref{eq:factor} reduces to~\eqref{eq:G0}, giving $e^{-\Gamma_A t}G_0(t)$ at $t\sim1/\Gamma_A$. Restricting both insertions to $q\lesssim g^2T$ gives a variance of order $T(g^2T)^3$, so~\eqref{eq:factor} bounds the direct contribution of these modes to $\kappa_B$ by $O(g^6T^3)$.

\emph{Dependence on the color channel.---}Coincident static Wilson lines see the same potential, so the rate depends on the square of their total color generator. If the slow evolution preserves each irreducible channel, division by the correlator without insertions leaves the difference of damping rates~\cite{SM}
\begin{equation}\label{eq:channels}
\begin{gathered}
\Gamma_{\mathrm{int}}-\Gamma_{\mathrm{ext}}
=\frac{g^2T}{8\pi}(C_{\mathrm{int}}-C_{\mathrm{ext}}),
\end{gathered}
\end{equation}
where $C_{\mathrm{int}}$ and $C_{\mathrm{ext}}$ are the quadratic Casimirs between and outside the insertions. The rates cancel for equal Casimirs.

For any nontrivial irreducible source representation, a single magnetic insertion in the color trace takes the singlet into the adjoint. The source Casimir sets the normalization, while $\Gamma_A$ and $q_c$ are the same for all such sources. A local singlet $B_i^aB_j^a$ is invariant under color rotations, so its connected correlator retains the $1/t^2$ tail of two Gaussian overdamped fields. In SU(2) the quintet projection of the bilinear, connected by a quintet Wilson line, acquires a factor $e^{-3\Gamma_A t}$ because its Casimir is $6$.

\begin{figure}[!b]
\includegraphics{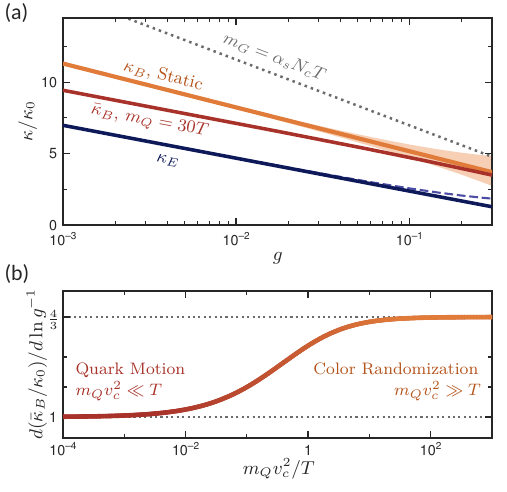}
\caption{(a) Magnetic and electric coefficients for $N_c=N_f=3$. The solid magnetic curves show $\kappa_B$ and its thermal average $\bar\kappa_B$ at $m_Q=30T$. The band estimates corrections to the static result. The dashed curve includes the next-to-leading-order correction to $\kappa_E$~\cite{CHM08b}. Dots use a magnetic mass $m_G=g^2N_cT/(4\pi)$~\cite{BL20}. (b) Logarithmic slope at fixed $m_Q/T$.}\label{fig:result}
\end{figure}

\emph{Quark motion and matching to hard scattering.---}A quark moving with velocity $\mathbf v_Q$ samples a phase $\mathbf q\cdot\mathbf v_Qt$ along its trajectory. At $q\sim q_c$ and $t\sim1/\Gamma_A$ this phase is of order $u=v_Q/v_c$, with $v_Q=|\mathbf v_Q|$. Even a nonrelativistic quark can cross a wavelength before its color relaxes because $v_c\sim g^{2/3}$. We therefore retain the phase and expand the remaining factors to leading order in $v_Q\ll1$, obtaining
\begin{equation}\label{eq:soft}
\begin{gathered}
\kappa_B^{\mathrm{soft}}(\mathbf v_Q)=\frac{g^2C_F}{3}
\int_{\mathbf q}^{q_*}
\operatorname{Re}\frac{4T}{\gamma_q+\Gamma_A+i\mathbf q\cdot\mathbf v_Q}\\
\simeq\kappa_0\left[\ln\frac{q_*}{q_c}-\ell(u)\right].
\end{gathered}
\end{equation}
The factor $4$ counts both transverse polarizations and both signs of $t$. At rest the radial integral gives $\tfrac13\ln[1+(q_*/q_c)^3]$, with no constant accompanying $\ln(q_*/q_c)$. With $x=q/q_c$, averaging over the angle between $\mathbf q$ and $\mathbf v_Q$ gives
\begin{equation}\label{eq:ell}
\begin{gathered}
\ell(u)=\int_0^\infty\!\frac{x^2\,dx}{1+x^3}
\left(1-\frac{\arctan z}{z}\right),\quad z=\frac{ux}{1+x^3}.
\end{gathered}
\end{equation}
Expanding~\eqref{eq:ell} at low speeds gives $\ell(u)\simeq2\pi u^2/(81\sqrt3)$ for $u\ll1$. Once $u\gg1$, $\ell(u)\simeq(\ln u-1)/2$ and the cutoff $q_ce^{\ell(u)}$ approaches $m_D\sqrt{\pi v_Q/(4e)}$, independent of $\Gamma_A$.

\begin{figure*}[t]
\includegraphics{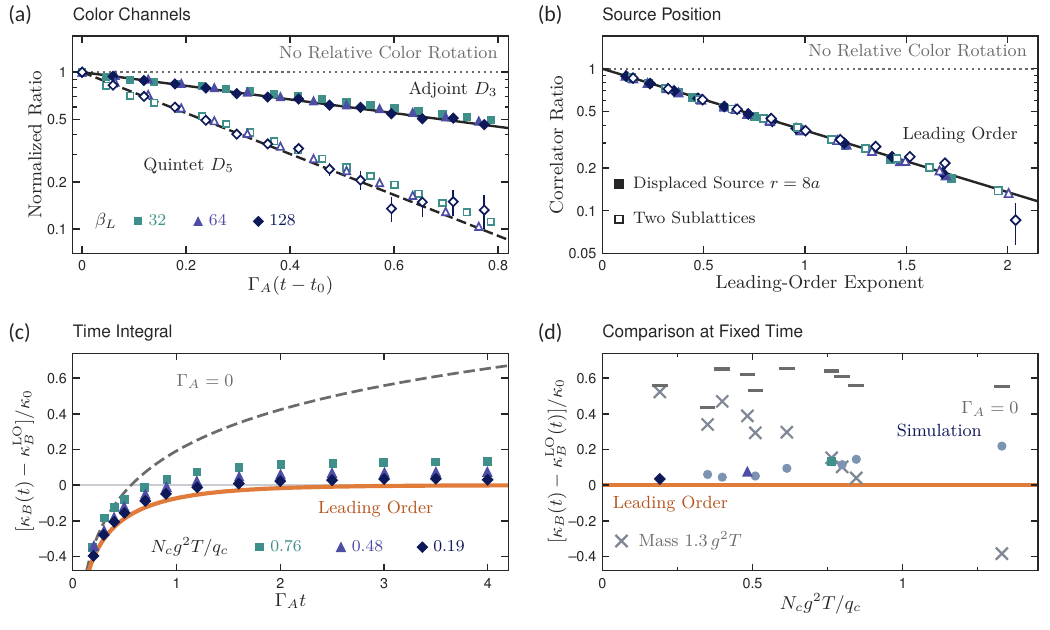}
\caption{Real-time SU(2) simulations at lattice spacing $a$, with $\beta_L=4/(g^2Ta)$. (a) Adjoint and quintet ratios $D_3$ and $D_5$ in pure gauge theory, normalized at the sample $t_0$ nearest $1/(4\Gamma_A^{\mathrm{LO}})$ using the LO lattice rate. Curves decay at $\Gamma_A$ and $3\Gamma_A$, respectively. Dotted lines in (a) and (b) denote a common rotation. (b)--(d) Simulations with an auxiliary HTL field. (b) Displaced-source ratio $(GP_r/G_r)^{1/2}$ (filled) and sublattice ratio $G_{\mathrm{even}}/G_{\mathrm{odd}}$ (open) versus minus the logarithm of their LO predictions. Shapes identify the ensembles in (c). (c) Time integral on even sites minus the asymptotic lattice prediction $\kappa_B^{\mathrm{LO}}$, with $\Gamma_A=\Gamma_{\mathrm{even}}$. Curves show continuum predictions with and without color relaxation. (d) Deviations from the finite-time lattice prediction $\kappa_B^{\mathrm{LO}}(t)$ for simulations (points) and calculations without color relaxation at magnetic mass zero (bars) or $1.3\,g^2T$ (crosses). Errors are statistical.}\label{fig:lattice}
\end{figure*}

Above $m_D$ the modes cease to be overdamped, but their zero-frequency magnetic spectrum remains $4T\sigma_q/q^2$ for $q\ll T$. Thus $\kappa_0$ still multiplies $dq/q$ in the matching region. Elastic scattering off a thermal parton of momentum $k$ contributes $\ln(2k/q_*)$~\cite{BL20,SM}, canceling the $q_*$ dependence of~\eqref{eq:soft}. Averaging over thermal partons and over heavy-quark velocities with Maxwell weight $e^{-m_Qv_Q^2/(2T)}$ gives
\begin{equation}\label{eq:result}
\begin{gathered}
\frac{\bar\kappa_B}{\kappa_0}=\ln\frac{2T}{q_c}-\langle\ell\rangle
+\frac32-\gamma_E+\frac{\zeta'(2)}{\zeta(2)}\\
{}+\frac{N_f}{2N_c+N_f}\left(\ln 2+\frac12\right).
\end{gathered}
\end{equation}
Here $\langle\ell\rangle=\langle\ell(v_Q/v_c)\rangle$, $\gamma_E$ is Euler's constant, and $\zeta$ is the Riemann zeta function. The thermal spin relaxation rate is $\bar\kappa_B/m_Q^2$~\cite{HHKSY22,SM}, with the static limit obtained by setting $\ell=0$.

For $N_c=N_f=3$, $\kappa_0=(16\pi/3)\alpha_s^2 T^3$ with $\alpha_s=g^2/(4\pi)$. Thermal averaging recovers the static result for $m_Q\gg T/v_c^2$, whereas motion sets the cutoff for $T\ll m_Q\ll T/v_c^2$. These two limits of~\eqref{eq:result}, together with the electric coefficient~\cite{CHM08}, give
\begin{equation}\label{eq:numbers}
\begin{gathered}
\kappa_B/\kappa_0=\tfrac43\ln(1/g)+2.098,\\
\bar\kappa_B/\kappa_0\simeq\ln(1/g)+\tfrac14\ln(m_Q/T)+1.679,\\
\kappa_E/\kappa_0=\ln(1/g)+0.074 .
\end{gathered}
\end{equation}
The heavy-mass expansion is nonuniform in $g$ because its first correction grows as $T/(m_Qv_c^2)$. As $m_Qv_c^2/T$ increases, the slope of $\bar\kappa_B/\kappa_0$ with respect to $\ln(1/g)$ at fixed $m_Q/T$ rises from $1$ to $4/3$ [Fig.~\ref{fig:result}(b)].

In the static limit, color exchange among hard partons gives logarithms of opposite signs at order $g^{2/3}$ in $\kappa_B/\kappa_0$. The band in Fig.~\ref{fig:result}(a) includes estimates of the $O(g)$ corrections and of the nonlogarithmic term at order $g^{2/3}$, which requires resumming multiple collisions~\cite{SM}. At $g\gtrsim1$ the scale hierarchy breaks down and comparison with lattice QCD requires nonperturbative input.

\emph{Real-time lattice tests.---}In classical SU(2) gauge theory we can compare color channels on the same gauge configurations. Normalizing the adjoint and quintet correlators by singlet correlators gives ratios $D_3$ and $D_5$ in which the magnetic decay cancels for Gaussian fields~\cite{SM}. Adjoint Wilson loops fix $\Gamma_A$ independently in Fig.~\ref{fig:lattice}(a). The Casimirs in~\eqref{eq:channels} predict that $D_5$ decays three times as fast as $D_3$. Over a common time interval the measured ratio $\Delta\ln D_5/\Delta\ln D_3$ ranges from $2.89$ to $3.20$. At $\beta_L=32$ the $7\%$ deviation exceeds the statistical error.

Displacing the source by $r$ from the magnetic insertions tests whether the field rotates with it. An auxiliary HTL field describing hard partons lets us vary $m_D$ independently of $g^2T$~\cite{BMR00}. The displaced correlator $G_r$ and the adjoint loop $P_r$ contain the same spatial Wilson lines, which cancel at LO in $(GP_r/G_r)^{1/2}$. A common rotation would keep this ratio at unity. Instead, the data follow the decay predicted for independent rotations, which approaches $e^{-\Gamma_A t}$ for $r\gg1/m_D$ [Fig.~\ref{fig:lattice}(b)]. After spatial gradient flow, even and odd sites sample nearly the same magnetic field, but stronger electric fluctuations on even sites accelerate color relaxation there. In all eight matched comparisons the integral is smaller on even sites, with differences $5\%$--$22\%$ larger than predicted at LO~\cite{SM}.

For the unsmeared field, the integral $\kappa_B(t)$ obtained by restricting~\eqref{eq:kB} to $|t'|\le t$ approaches a plateau [Fig.~\ref{fig:lattice}(c)]. Between roughly $1.25$ and $2.5$ color relaxation times, defined with the site-averaged rate, all ten ensembles show less than half the increase predicted without color relaxation. At the later time [Fig.~\ref{fig:lattice}(d)], a correction proportional to $N_cg^2T/q_c$ fits the excess over lattice LO poorly with statistical errors alone. The fit becomes acceptable if we assume an additional independent uncertainty of $0.02\,\kappa_0$ per ensemble. Replacing color relaxation by a single magnetic mass proportional to $g^2T$ fails even with the same correction and uncertainty~\cite{SM}. These tests probe momenta near $q_c$. Since the lowest nonzero momenta exceed $g^2T$, the bound at the magnetic scale follows from~\eqref{eq:factor} and magnetostatic power counting.

\emph{Frequency dependence.---}The time scale for saturation also appears in the static spectrum $\kappa_B(\omega)$, defined by inserting $e^{i\omega t}$ into~\eqref{eq:kB}. For $|\omega|\ll m_D$, subtracting the zero-frequency value removes the short-time contribution at LO. Fourier transforming the exponentially damped $1/|t|$ tail gives
\begin{equation}\label{eq:spectrum}
\begin{gathered}
\kappa_B(\omega)-\kappa_B=-\frac{\kappa_0}{6}\ln\left(1+\frac{\omega^2}{\Gamma_A^2}\right).
\end{gathered}
\end{equation}
The width of the plateau in~\eqref{eq:spectrum} and the momentum cutoff in~\eqref{eq:qc} thus measure the same rate $\Gamma_A$. For $|\omega|\ll\Gamma_A$, the spectral function $\rho_B(\omega)\simeq\omega\kappa_B(\omega)/(2T)$ is linear in frequency, as assumed in Euclidean reconstructions~\cite{BDL22,BLMP23,ACKMS24,Bollweg25}. In compact quarkonium, spin transitions probe related correlators~\cite{YY24,LL26a,BFMP26a,BKST26} at frequencies that can exceed $\Gamma_A$ because of the singlet-octet energy gap~\cite{SM}.

\emph{Conclusion.---}The lifetime of a magnetic fluctuation need not determine how long it drives coherent spin precession. Debye-screened scattering randomizes a static heavy quark's color relative to the field, cutting off the $1/|t|$ tail at $t\sim1/\Gamma_A$ while leaving local color singlets invariant. Since $q_c\sim g^{4/3}T$ lies parametrically above $g^2T$, the complete leading-order spin relaxation rate is perturbatively calculable. Motion through the field sets the cutoff once $v_c\ll v_Q\ll1$. In the static limit, electric fluctuations at the Debye scale regulate the contribution of much longer-wavelength magnetic fields to spin relaxation without generating a static magnetic screening mass.

\begin{acknowledgments}
This work was supported in part by the National Natural Science Foundation of China under Grant Nos. 12235016 and 12221005.
\end{acknowledgments}

\emph{Data availability.---}The analytical derivations and numerical results are presented in this Letter and its Supplemental Material.

\nocite{AY00,BP90,BKS92,Reb92,LS90,Pis93,PPS93,He26a,SY23,KDCJ26a,Lai21,LPT07,LMPT09,Teper98,AAK01}
\bibliography{refs}

\end{document}


\title{Supplemental Material for ``Color Randomization Makes Heavy-Quark Spin Relaxation Perturbative''}

\author{Zi-Hao Liu}
\email[Contact author: ]{zihaomology@gmail.com}
\affiliation{School of Physical Sciences, University of Chinese Academy of Sciences, Beijing 101408, China}
\author{Mei Huang}
\email[Contact author: ]{huangmei@ucas.ac.cn}
\affiliation{School of Nuclear Science and Technology, University of Chinese Academy of Sciences, Beijing 101408, China}

\maketitle

The spin of a heavy quark couples to the chromomagnetic field projected onto the quark's color. We use the autocorrelation of this projection to calculate the spin relaxation rate at leading order (LO) in an equilibrium SU($N_c$) plasma at temperature $T$, weak coupling $g$, and zero chemical potential. Section~\ref{sec:soft} gives the magnetic lifetime and the color relaxation rate of the static source. Section~\ref{sec:indep} shows how the relative rotation enters the gauge-invariant correlator and which color channels it affects. Matching to hard scattering fixes the constant under the logarithm (Sec.~\ref{sec:hard}). Sections~\ref{sec:moving}--\ref{sec:spectrum} derive the velocity dependence, the first corrections to the static result, and the relation between the magnetic spectrum and spin relaxation. In classical SU(2) simulations we separate magnetic decay from color relaxation by comparing color channels (Sec.~\ref{sec:lattice}) and by varying the source position on the same gauge configurations (Sec.~\ref{sec:htl}). Equation and figure numbers without the prefix S refer to the Letter.

We use $\hbar=c=k_B=1$, the Fourier convention $e^{-i\omega t+i\mathbf q\cdot\mathbf x}$ for a mode, and the measures $\int_{\mathbf k}=\int d^3k/(2\pi)^3$ and $\int_v=\int d\Omega_{\mathbf v}/(4\pi)$, where $\mathbf v$ is a unit velocity. There are $N_f$ massless quark flavors and the dilute heavy quark has mass $m_Q\gg T$. We normalize the fundamental generators by $\operatorname{tr}(t^at^b)=\delta^{ab}/2$ and define $[t^a,t^b]=if^{abc}t^c$. For adjoint vectors we use $(X\times Y)^a=f^{abc}X^bY^c$, with color indices $a,b,c=1,\ldots,N_c^2-1$ and spatial indices $i,j,k=1,2,3$. In terms of the gauge potentials $A_0,\mathbf A$, the covariant derivatives and the chromoelectric and chromomagnetic fields are
\begin{equation*}
\begin{gathered}
D_tX=\partial_tX-gA_0\times X,\quad\mathbf D X=\nabla X+g\mathbf A\times X,\\
\mathbf E=-\partial_t\mathbf A-\mathbf D A_0,\quad
B_i=\epsilon_{ijk}\big(\partial_j A_k+\tfrac g2 A_j\times A_k\big).
\end{gathered}
\end{equation*}
With fundamental Casimir $C_F=(N_c^2-1)/(2N_c)$ and squared Debye mass $m_D^2=g^2T^2(N_c/3+N_f/6)$, we express the transport coefficients in units of $\kappa_0=g^2 C_F T m_D^2/(6\pi)$. We denote the static coefficient in (1) by $\kappa_B$ and the thermal average of the velocity-dependent coefficient by $\bar\kappa_B$. The color relaxation rate of a static adjoint source, $\Gamma_A=g^2N_cT/(8\pi)$, equals the magnetic damping rate at $q_c=(\frac\pi4 m_D^2\Gamma_A)^{1/3}$. Two dimensionless quantities govern the first corrections to the static logarithm,
\begin{equation}\label{eq:yc}
\begin{gathered}
y_c=\frac{q_c^2}{m_D^2}=\frac{g^2N_cT}{32\,q_c}\propto g^{2/3},\quad L=\ln\frac{m_D}{q_c},
\end{gathered}
\end{equation}
where $L$ grows only logarithmically as $g\to0$. For $N_c=N_f=3$, we obtain $q_c=0.520\,g^{4/3}T$, $y_c=0.180\,g^{2/3}$, $L=0.857+\frac13\ln\frac1g$, and the crossover speed $v_c=\Gamma_A/q_c=0.230\,g^{2/3}$. For $N_f=0$ the corresponding coefficients are $0.454$, $0.206$, $0.789$, and $0.263$.

\section{Color transport and soft magnetic fluctuations}\label{sec:soft}

The forward and backward branches of the closed time contour in (1) describe the heavy-quark amplitude and its conjugate. Along the static trajectory, $U_{t,t'}$ transports fundamental color from $t'$ to $t$, with $U_t=U_{t,-\infty}$. For $|\omega|\ll T$ both branches see the same classical soft fluctuations at LO~\cite{CHM08b}. The color trace selects the singlet, represented by the identity matrix. Inserting $B_i=B_i^at^a$ maps the identity into the traceless subspace, which transforms in the adjoint representation. Together the two Wilson-line self-energies and the exchange across the contour act on a fundamental color matrix $\mathcal X$ through
\begin{equation*}
\begin{gathered}
\relax[t^a,[t^a,\mathcal X]]=2C_F \mathcal X-2t^a\mathcal X t^a=N_c\mathcal X-\operatorname{tr}(\mathcal X)\,\mathbf 1 .
\end{gathered}
\end{equation*}
Because the double commutator annihilates the identity and gives $N_c\mathcal X$ for traceless $\mathcal X$, the Wilson lines cancel outside the insertions. Between them, the adjoint Wilson line $U_A$ describes parallel transport of the color vector $Q$ according to $\dot Q=gA_0(t,\mathbf 0)\times Q$. The identity $\operatorname{tr}(t^a U_{t,0}t^b U_{0,t})=U_A^{ab}(t,0)/2$ gives the factor $1/(2N_c)$ in (3). For momenta outside the classical regime we match directly to QCD in Sec.~\ref{sec:hard}.

Soft gauge fields with wave numbers $q,k\ll T$ obey the non-Abelian Vlasov equations, which generate the hard thermal loop (HTL) effective action~\cite{BI02},
\begin{equation}\label{eq:vlasov}
\begin{gathered}
(D_t+\mathbf v\cdot\mathbf D)W=\mathbf v\cdot\mathbf E,\quad \mathbf D\cdot\mathbf E=m_D^2\!\int_v\!W,\quad \mathbf D\times\mathbf B-D_t\mathbf E=m_D^2\!\int_v\!\mathbf v\,W ,
\end{gathered}
\end{equation}
where the auxiliary field $W(\mathbf x,\mathbf v,t)$ describes color fluctuations of the distribution of hard partons moving in the direction $\mathbf v$. With this normalization the induced charge density is $m_D^2\int_v W$, and the freely streaming solution $W_h$ of the homogeneous equation carries thermal fluctuations. Suppressing the momentum-conserving delta function, the equilibrium correlator is
\begin{equation}\label{eq:noise}
\begin{gathered}
\langle W_h^a(\mathbf v)W_h^b(\mathbf v')\rangle_{\omega,\mathbf k}=\frac T{m_D^2}\,\delta^{ab}\delta(\mathbf v,\mathbf v')\,2\pi\delta(\omega-\mathbf v\cdot\mathbf k),\quad \int_{v'}\delta(\mathbf v,\mathbf v')=1 .
\end{gathered}
\end{equation}
In Coulomb gauge, $\nabla\cdot\mathbf A=0$, a transverse mode with $|\omega|\ll q=|\mathbf q|$ induces a current $-\sigma_q\partial_t\mathbf A$. Writing $\hat{\mathbf q}=\mathbf q/q$ and $\mathbf v_T=\mathbf v-(\mathbf v\cdot\hat{\mathbf q})\hat{\mathbf q}$, we obtain
\begin{equation*}
\begin{gathered}
\sigma_q=\frac{\pi m_D^2}{2}\int_v\mathbf v_T^2\,\delta(\mathbf v\cdot\mathbf q)=\frac{\pi m_D^2}{4q},\quad
\sigma_q\partial_t\mathbf A+q^2\mathbf A=\boldsymbol\zeta_T,\quad
\boldsymbol\zeta_T=m_D^2\int_v\mathbf v_T W_h .
\end{gathered}
\end{equation*}
For $q\ll m_D$ the transverse modes have a pole at $\omega=-i\gamma_q$, with $\gamma_q=q^2/\sigma_q$. Current fluctuations in~\eqref{eq:noise} have strength $2T\sigma_q$ per transverse polarization and color, giving an equilibrium variance $T/q^2$ for the corresponding component of the gauge potential. Taking the curl supplies a factor $q^2$, so each polarization contributes $T$ to the magnetic variance. Summing over colors and integrating $2T e^{-\gamma_q |t|}$ over momentum gives the tail in (4).

Near and above $m_D$, the transverse modes cease to relax exponentially. The time integral depends on the slope at zero frequency of the imaginary part of the retarded propagator $\Delta_T=(q^2-\omega^2+\Pi_T)^{-1}$, where $\Pi_T$ is the transverse HTL self-energy. Our Fourier convention gives $-\operatorname{Im}\Pi_T/\omega\to\sigma_q$, so the magnetic spectrum summed over polarizations tends to $4Tq^2\lim_{\omega\to0}\operatorname{Im}\Delta_T/\omega=4T/\gamma_q$. The same coefficient therefore multiplies $dq/q$ on both sides of the Debye scale.

Gauss's law in~\eqref{eq:vlasov} gives $A_0=m_D^2\Delta_L\int_v W_h$, with $\Delta_L=(k^2+\Pi_L)^{-1}$ and longitudinal self-energy $\Pi_L(0,k)=m_D^2$. By~\eqref{eq:noise} the zero-frequency potential correlator per color is $\pi m_D^2T/[k(k^2+m_D^2)^2]$. Time ordering restricts the relative time to $t>0$. Since the classical potential correlator is even in time, the rate contains half its integral over the real axis, giving (5) and $\langle U_A^{ab}(t,0)\rangle=\delta^{ab}e^{-\Gamma_A t}$ at LO for $t>0$. Below, $\langle U_A(t)\rangle$ denotes the coefficient of $\delta^{ab}$ in Coulomb gauge. Keeping the finite correlation time in the second cumulant gives
\begin{equation}\label{eq:cumulant}
\begin{gathered}
\left.\ln\langle U_A(t)\rangle\right|_{2}\simeq-\Gamma_At+\Big(\frac1{8\pi}-\frac{3\pi}{128}\Big)\frac{g^2N_cT}{m_D},\quad t\gg\frac1{m_D},
\end{gathered}
\end{equation}
where the constant in parentheses is $-0.034$. In the fourth cumulant, crossed gluon exchange shifts $\Gamma_A$ at relative order $(g^2N_cT/m_D)\ln(m_Dt)$ through long-wavelength plasmons that rotate the line and field together. We evaluated the time-ordered SU(2) adjoint line by Monte Carlo sampling of a Gaussian $A_0$ field with the full HTL spectrum. At $g^2N_cT/m_D=0.25$ the result agrees with the sum of the two cumulants within $1.7$ standard deviations up to $\Gamma_At=3.9$. For example, at $\Gamma_At=0.895$ we find $\ln\langle U_A\rangle=-0.948(3)$, compared with $-0.949$ for both cumulants and $-0.907$ for the second alone.

Replacing the endpoint $\mathbf B$ insertions by $\nabla A_0$ gives the longitudinal exchange diagram~(D) in the next-to-leading-order (NLO) calculation of $\kappa_E$~\cite{CHM08b} and reproduces its coefficient $0.0675$. On the time scale $1/\Gamma_A$ these corrections are suppressed by $g$ up to logarithms.

\section{Relative color rotation of the source and the magnetic field}\label{sec:indep}

The decay of an open Wilson line in Coulomb gauge need not survive in (3). A time-dependent gauge transformation rotates both ends of the line together with the magnetic insertions and leaves the correlator invariant. The screened electric fluctuations in (5) vary over a Debye length, whereas the magnetic field at $t\sim1/\Gamma_A$ varies over the much larger distance $1/q_c$. This separation lets us follow the local rotation of the source while resolving the current that sustains the long-wavelength field.

\subsection{Color diffusion on the time scale of magnetic relaxation}\label{sec:temporal}

In temporal gauge $A_0=0$ the Wilson line is unity. An auxiliary adjoint vector $Q$, drawn independently of the plasma from a color-invariant distribution with $\langle Q^a Q^b\rangle=\delta^{ab}$, stays constant along the static trajectory. Averaging over $Q$ expresses $G(t)$ as the autocorrelation of $F_i=Q^a B_i^a(\mathbf 0)$ summed over $i$. In $\partial_t\mathbf A=-\mathbf E$ we decompose
\begin{equation}\label{eq:split}
\begin{gathered}
\mathbf E=-\mathbf D\varphi+\mathbf E_T,\quad\mathbf D\cdot\mathbf E_T=0,\quad\varphi=(-\mathbf D^2)^{-1}\,\mathbf D\cdot\mathbf E,
\end{gathered}
\end{equation}
where the inverse excludes covariantly constant zero modes. The displacement $\delta\mathbf A=\mathbf D\varphi\,dt$ is an infinitesimal gauge transformation of the spatial field. For a functional invariant under simultaneous transformations of $\mathbf A$ and $Q$, varying $\mathbf A$ alone gives the same change as varying $Q$ alone by $g\varphi(\mathbf 0)\times Q\,dt$. Indeed, $\mathbf D\times\mathbf D\varphi=g\mathbf B\times\varphi$ gives
\begin{equation*}
\begin{gathered}
\partial_t F_i=g(\varphi\times Q)\cdot B_i-Q\cdot(\mathbf D\times\mathbf E_T)_i
=-Q\cdot(\mathbf D\times\mathbf E)_i .
\end{gathered}
\end{equation*}
The longitudinal displacement drops out of an invariant of the spatial field alone~\cite{ASY99b}, but it generates the relative rotation in (6) when the field is measured against $Q$.

For $q_c\ll k_*\ll m_D$ we smooth each magnetic insertion by spatial gradient flow over a radius of order $1/k_*$. We keep the notation $F_i$ for the smoothed observable and call its correlator $G_<(t)$. The flowed field transforms at the insertion point, so (6) still contains the local, unsmeared $\varphi(\mathbf 0)$ even when the magnetic field varies little over the smoothing radius. In temporal gauge a calculation linear in the gauge field retains the infrared logarithm~\cite{LL26a}. The rotation above enters through the nonlinear term $g\mathbf B\times\varphi$ in the covariant curl.

We separate fluctuations of the potential at $k_*$ in a fixed slow background, using the eigenvalues $k^2$ of its adjoint covariant Laplacian $-\mathbf D^2$. The matching at $k\sim m_D$ uses the leading term in an expansion in the slow gradients and field strength, for which these modes are plane waves. We denote the fluctuating charge density by $m_D^2n$ and the longitudinal potential it generates at zero frequency by $\varphi_n$. A longitudinal field $-\mathbf D\varphi_n$ induces $W=-\varphi_n$ in~\eqref{eq:vlasov}, since the streaming term is then $-\mathbf v\cdot\mathbf D\varphi_n$. Gauss's law and the induced current give
\begin{equation*}
\begin{gathered}
-\mathbf D^2\varphi_n=m_D^2(n-\varphi_n),\quad
\varphi_n=\frac{m_D^2}{m_D^2-\mathbf D^2}\,n,\quad
-m_D^2\int_v\mathbf v\,\varphi_n=0 .
\end{gathered}
\end{equation*}
The induced distribution screens the potential without driving a color current because it is isotropic in velocity. In the linearized theory $n=\int_v W_h$ and $\varphi=\varphi_n$ at zero frequency. At $k\sim m_D$ the factor $m_D^2/(m_D^2+k^2)$ averages $n$ with the spatial kernel $m_D^2 e^{-m_D|\mathbf x|}/(4\pi|\mathbf x|)$ and gives the screened spectrum of Sec.~\ref{sec:soft}. For the part above $k_*$, denoted by $\varphi_>$, \eqref{eq:noise} gives
\begin{equation}\label{eq:slice}
\begin{gathered}
\int\!dt\,\langle\varphi^a(t,\mathbf 0)\varphi^b(0,\mathbf 0)\rangle_{k>k_*}=\delta^{ab}\!\int_{k>k_*}\!\frac{d^3k}{(2\pi)^3}\,\frac{\pi m_D^2T}{k(k^2+m_D^2)^2}=\delta^{ab}\,\frac{T}{4\pi}\,\frac{m_D^2}{m_D^2+k_*^2}.
\end{gathered}
\end{equation}

The same partons supply a fluctuating current $\boldsymbol\zeta=m_D^2\int_v\mathbf v W_h$. At fixed nonzero $\mathbf k$ the mixed spectrum at zero frequency is proportional to $\int_v\mathbf v\,\delta(\mathbf v\cdot\mathbf k)=0$. For the transverse current, $\int_v\mathbf v_T\delta(\omega-\mathbf v\cdot\mathbf k)=0$ at every frequency by azimuthal symmetry about $\mathbf k$. Screening preserves these zeros. Translational invariance also pairs only opposite momenta, so the fast potential and the current at $q\sim q_c$ have disjoint support at linear order. An insertion of slow momentum $O(q_c)$ across the cutoff samples a shell of width $O(q_c)$ about $k_*$, carrying only $O(q_c k_*/m_D^2)$ of the total spectral weight in (5). Section~\ref{sec:noise} derives the mixed spectrum in a general static background.

The hierarchy $\Gamma_A=\gamma_{q_c}\ll\gamma_{k_*}\ll k_*$ allows us to average the longitudinal fluctuations over a time interval $\Delta t$ satisfying $k_*^{-1}\ll\Delta t\ll\gamma_{k_*}^{-1}$. During this interval even the fastest retained overdamped modes change little in a frame that follows the longitudinal displacement in~\eqref{eq:split}. In this frame the relative rotation acts on $Q$. The fast transverse electric field at linear order integrates to a difference of potentials with bounded variance. The angle $\Delta\theta^a=g\int_0^{\Delta t}dt\,\varphi_>^a(t,\mathbf 0)$ has a variance that grows with $\Delta t$. The time integral weights the spectrum by $4\sin^2(\omega\Delta t/2)/\omega^2$, which selects its zero-frequency value in the term linear in $\Delta t$. Thus
\begin{equation*}
\begin{gathered}
\frac{\langle\Delta\theta^a\Delta\theta^b\rangle}{\Delta t}
\simeq\delta^{ab}\frac{g^2T}{4\pi}\frac{m_D^2}{m_D^2+k_*^2}.
\end{gathered}
\end{equation*}
Fast plasma oscillations at nonzero frequency make bounded contributions to this second moment.

To average the current fluctuations over the same interval, we need to resolve their zero-frequency spectrum while the magnetic field is effectively static. An explicit choice of auxiliary infrared wave number $q_{\mathrm{IR}}=q_c^2/m_D$ and separation scale $k_*=(q_c^3m_D)^{1/4}$ gives
\begin{equation*}
\begin{gathered}
\frac{\gamma_{k_*}}{q_{\mathrm{IR}}}=\frac4\pi\left(\frac{q_c}{m_D}\right)^{1/4}\to0,\quad
q_{\mathrm{IR}}^{-1}\ll\Delta t\ll\gamma_{k_*}^{-1}.
\end{gathered}
\end{equation*}
For $q_{\mathrm{IR}}\lesssim q\lesssim k_*$, the frequency resolution $1/\Delta t\ll q$ then suffices to sample the current spectrum near zero frequency, while $\gamma_q\Delta t\ll1$. Modes below $q_{\mathrm{IR}}$ remain in the slow evolution. We bound their integrated contribution, including the cross term with the other modes, using~\eqref{eq:bound}.

Over one Debye correlation time the mean squared rotation is $O(g^2T/m_D)$, since the variance of the potential at this scale is $O(Tm_D)$. At $t\sim1/\Gamma_A$ successive pairs of fast fluctuations accumulate to order unity. Overlapping pairs and loop corrections at the Debye scale are suppressed by $g^2T/m_D$ up to logarithms. The finite correlation time also changes the endpoint normalization at this order, as in~\eqref{eq:cumulant}. A single exchange with $k\sim m_D$ cannot join two slow magnetic legs because their momentum difference is $O(q_c)$. These estimates leave the second moment of the fast rotation as the leading term in the conditional evolution of the source.

At leading order in the separation of scales, the fast potential and the transverse current driving the slow field are jointly Gaussian. Their disjoint momentum support in the linearized theory makes their cross correlation vanish at all time separations. The angular covariance is diagonal in color and even in time, so time ordering gives $\tfrac12\langle\Delta\theta^a\Delta\theta^b\rangle\mathcal J^a\mathcal J^b$ in the evolution over one interval. With brackets now conditional on the initial state, (6) gives
\begin{equation}\label{eq:generator}
\begin{gathered}
\frac{d}{dt}\langle F_i\rangle=\Big\langle\Big[\frac{g^2T}{8\pi}\,\frac{m_D^2}{m_D^2+k_*^2}\,\mathcal J^a\mathcal J^a+\mathcal L\Big]F_i\Big\rangle,\quad \mathcal J^a=f^{abc}Q^b\frac{\partial}{\partial Q^c}.
\end{gathered}
\end{equation}
Here $\mathcal L$ generates the remaining evolution, including magnetic relaxation, fluctuations of the current, collisions and rotations from the residual potential. We retain any kinetic variables needed to describe the memory of the longer wavelengths. The probe has no effect on the plasma dynamics and evolves linearly in $Q$. Consequently $\mathcal L$ preserves the space of functions linear in $Q$, on which $\mathcal J^a\mathcal J^a=-N_c$. The diffusion term in~\eqref{eq:generator} is a scalar on this space. Iterating the conditional evolution and averaging over equilibrium initial states gives, for $t>0$,
\begin{equation}\label{eq:factor}
\begin{gathered}
G_<(t)=e^{-\Gamma_>t}\,\big\langle F_i\,e^{\mathcal Lt}F_i\big\rangle,\quad\Gamma_>=\Gamma_A\,\frac{m_D^2}{m_D^2+k_*^2}.
\end{gathered}
\end{equation}
In the weak-coupling limit at fixed positive $\Gamma_A t$, the modes in (4) have $q\sim q_c$. They pass through the smoothing unchanged as $q_c/k_*\to0$, while $\Gamma_>\to\Gamma_A$ as $k_*/m_D\to0$. In this limit the remaining correlator tends to $G_0(t)$ because the corrections to collisionless magnetic relaxation vanish at $q\sim q_c$ (Sec.~\ref{sec:noise}). This gives the factor $e^{-\Gamma_A t}$ multiplying the magnetic tail.

To recover the local correlator in the time integral, we restore the short-wavelength contribution without color relaxation and check the error in the part that depends on $\Gamma_A$. At linear order a spatial gradient-flow time $s\sim k_*^{-2}$ multiplies each insertion by $e^{-sq^2}$. In the overdamped approximation the change due to smoothing in the difference between the static integrals with and without color relaxation, in units of $\kappa_0$, is bounded by
\begin{equation*}
\begin{gathered}
\int_0^\infty\frac{dq}{q}\,(1-e^{-2sq^2})\frac{\Gamma_A}{\gamma_q+\Gamma_A}
\le 2s q_c^2\int_0^\infty\frac{x\,dx}{1+x^3}
=\frac{4\pi}{3\sqrt3}\,s q_c^2,\quad x=q/q_c .
\end{gathered}
\end{equation*}
The integral on the left combines the two differences before removing the infrared cutoff. Extending its positive integrand to infinity bounds the error over the overdamped range. It vanishes as $q_c/k_*\to0$, so smoothing leaves the constant under the logarithm unchanged. Section~\ref{sec:hard} treats the spectrum near and above $m_D$.

For wavelengths much longer than $1/q_c$, the bound in (7) needs only stationarity of the remaining dynamics. The equilibrium measure of the plasma times the invariant distribution of $Q$ is stationary under the full evolution and under the fast rotation separately, hence also under $\mathcal L$. Conditional averaging then gives $\langle(e^{\mathcal L t}F_i)^2\rangle\le\langle F_i^2\rangle$. Applying the Cauchy--Schwarz inequality to~\eqref{eq:factor} yields
\begin{equation}\label{eq:bound}
\begin{gathered}
|G_<(t)|\le e^{-\Gamma_>t}\langle F_i F_i\rangle .
\end{gathered}
\end{equation}
Within this leading effective theory we can increase the flow radius at one insertion to $1/q_{\mathrm{IR}}$. Its variance is of order $Tq_{\mathrm{IR}}^3$, while the other insertion has variance of order $Tk_*^3$. The same inequality bounds their correlation by the geometric mean of the variances times $e^{-\Gamma_>t}$. After integration over both signs of time, the contribution to (3) in units of $\kappa_0$ is at most of order
\begin{equation*}
\begin{gathered}
\frac{(q_{\mathrm{IR}}k_*)^{3/2}}{m_D^2\Gamma_>}
=O\!\left[\left(\frac{k_*}{m_D}\right)^{3/2}\right].
\end{gathered}
\end{equation*}
Consequently even the cross term between the longer wavelengths and the rest of the smoothed field vanishes in the matching limit. Above $q_{\mathrm{IR}}\gg g^2T\ln(1/g)$, the expansion in collisions and magnetic interactions is perturbative (Sec.~\ref{sec:noise}).

For the direct contribution of the nonperturbative magnetic scale we restrict both insertions to wavelengths of order $1/(g^2T)$ or longer. Magnetostatic power counting gives a variance of order $T(g^2T)^3$. Integrating~\eqref{eq:bound} over time gives at most $2\langle F_i F_i\rangle/\Gamma_>$, so these modes contribute at most $O(g^2T(g^2T)^3/\Gamma_A)=O(g^6T^3)$ directly to (3).

\subsection{Charge and current fluctuations in a magnetic background}\label{sec:noise}

Fluctuations with momenta below $k_*$ can both rotate the source and drive the magnetic field. To estimate their effect on~\eqref{eq:factor}, we first bound the mixed contribution to diffusion. The fraction of (5) below $k_*$ is $k_*^2/(m_D^2+k_*^2)$. For a magnetic mode normalized to unit thermal variance the diffusion coefficient is $\gamma_q$, by the fluctuation-dissipation relation in Sec.~\ref{sec:soft}. Positivity of the joint noise covariance bounds the mixed term by twice the geometric mean of the two diagonal contributions. At $q\sim q_c$ this gives the estimate
\begin{equation*}
\begin{gathered}
2\left(\Gamma_A\frac{k_*^2}{m_D^2+k_*^2}\,\gamma_q\right)^{1/2}
=O\big(\Gamma_A k_*/m_D\big).
\end{gathered}
\end{equation*}
The collisionless integral below $k_*$ is dominated by $k\sim k_*$. Restricting it to the momenta $k\lesssim q_c$ that connect two slow magnetic modes gives a relative bound of order $q_c/m_D\sim g^{1/3}$.

At zero chemical potential a symmetry fixes the mixed diffusion coefficient itself. For a static background $\mathbf A(\mathbf x)$, time reversal combined with charge conjugation leaves $\mathbf A$ and $\boldsymbol\zeta$ invariant and reverses $\mathbf E$ and $n$. The symmetrized correlator is odd in the time difference, so at arbitrary positions and colors
\begin{equation*}
\begin{gathered}
\int\!dt\,\big\langle\{n^a(t,\mathbf x),\zeta_i^b(0,\mathbf y)\}\big\rangle_{\mathbf A}=0 .
\end{gathered}
\end{equation*}
This zero-frequency identity excludes a relative $g^{1/3}$ correction from the mixed covariance even for non-Gaussian fluctuations. At $|\omega|\ll k$ the first regular term in the mixed spectrum is suppressed by $\omega/k$.

For $k\ll m_D$ the screened response derived in Sec.~\ref{sec:temporal} reduces to $\varphi_n=n$ at leading order in $k^2/m_D^2$. The induced density $-m_D^2n$ cancels the fluctuation $m_D^2n$, leaving the electric field in the form
\begin{equation}\label{eq:decomp}
\begin{gathered}
\mathbf E=-\mathbf Dn+\mathbf E_\zeta,
\end{gathered}
\end{equation}
where $\mathbf E_\zeta$ solves the remaining magnetic equation with current noise $\boldsymbol\zeta$ and zero net charge fluctuation. This split specifies the origin of the fluctuations. In a nonuniform background $\mathbf E_\zeta$ need not coincide with the covariantly transverse projection $\mathbf E_T$ in~\eqref{eq:split}.

In kinetic theory the color collision operator $\mathcal C$ in~\eqref{eq:coll} acts on the velocity dependence of $W$. Its angular zero mode is essential for screening. For $|\omega|\ll k\ll m_D$, the quasistatic limit of~\eqref{eq:vlasov} with collisions and their thermal noise $\xi$ is~\cite{Bodeker98,ASY99a,ASY99b,AY00}
\begin{equation}\label{eq:slow}
\begin{gathered}
(\mathbf v\cdot\mathbf D+\mathcal C)\,W=\mathbf v\cdot\mathbf E+\xi,\quad\int_vW=0,\quad\mathbf D\times\mathbf B=m_D^2\!\int_v\!\mathbf v\,W .
\end{gathered}
\end{equation}
Since $\mathcal C$ annihilates velocity-independent functions, $-\mathbf D n$ induces precisely $W=-n$ and zero current. The remaining solution in~\eqref{eq:decomp} includes the magnetic restoring force $\mathbf D\times\mathbf B$. The neutrality constraint in~\eqref{eq:slow} fixes the angular average of the full solution, including the fluctuating part.

With $\mathcal G=(\mathbf v\cdot\mathbf D+\mathcal C+0^+)^{-1}$, the noise gives $n=\int_v\mathcal G\xi$ and $\boldsymbol\zeta=m_D^2\int_v\mathbf v\,\mathcal G\xi$. The collision operator is symmetric and invariant under velocity reversal, whereas the streaming operator is anti-Hermitian and changes sign. The thermal noise has covariance $2T\mathcal C/m_D^2$ per unit time~\cite{AY00}. Since $\mathcal G^{-1}+(\mathcal G^\dagger)^{-1}=2(\mathcal C+0^+)$, the identity
\begin{equation*}
\begin{gathered}
\mathcal G\big[\mathcal G^{-1}+(\mathcal G^\dagger)^{-1}\big]\mathcal G^\dagger
=\mathcal G+\mathcal G^\dagger
\end{gathered}
\end{equation*}
gives the zero-frequency covariance of $\mathcal G\xi$ as $(T/m_D^2)(\mathcal G+\mathcal G^\dagger)$. In the collisionless limit the homogeneous fluctuations in~\eqref{eq:noise} supply the spectral weight on the streaming pole. Projecting onto the charge and current gives
\begin{equation}\label{eq:uncorr}
\begin{gathered}
\int\!dt\,\langle n(t,\mathbf x)\,\zeta_i(0,\mathbf y)\rangle=T\!\int_v\int_{v'}v'_i\,\big[\mathcal G+\mathcal G^\dagger\big](\mathbf x,\mathbf v;\mathbf y,\mathbf v')=0,
\end{gathered}
\end{equation}
because reversing both velocities interchanges $\mathcal G$ and $\mathcal G^\dagger$ and reverses $v'_i$. The screened inverse in Sec.~\ref{sec:temporal} acts only on position and color, so the cancellation also holds after screening. We checked~\eqref{eq:uncorr} and the response to $-\mathbf Dn$ in discretized kinetic theory with random SU(2) background fields.

The two-point identity allows higher moments such as $\langle nn\boldsymbol\zeta\rangle$. In the absence of a background, a correlation of charges at the origin with one current at $\mathbf y$ points along $\mathbf y$ for any time ordering and therefore has no transverse component. A smooth background first affects a short path through the flux $gB/m_D^2$, which is of order $g$ for $\langle B^2\rangle\sim Tq_c^3$. Rotational invariance also excludes a term linear in the magnetic field in the local scalar rate. Thus the leading fast diffusion coefficient is independent of the slow field.

For comparison, in the long-wavelength approximation $\varphi_n=n$, the variance at the source involves propagation of a hard parton back to its starting point. A straight trajectory cannot return at positive time, and a path with one collision must retrace itself, giving unit parallel transport. Enclosing magnetic flux requires at least two changes of direction. Since exchanges between $q_c$ and $m_D$ randomize hard-parton color at $\gamma_g\simeq2L\,\Gamma_A$, two collisions within one Debye transit time cost a factor of order $(\gamma_g/m_D)^2\sim g^2\ln^2(1/g)$. For the screened potential the two endpoints are integrated over a Debye volume and can be distinct even for a straight path. The flux estimate above accounts for this spatial resolution.

At $g^2T\ll k\ll\gamma_g$, collisions modify the potential spectrum through the color conductivity of order $m_D^2/\gamma_g$~\cite{ASY99b,AY00}. By the fluctuation-dissipation relation the longitudinal electric spectrum at zero frequency is of order $T\gamma_g/m_D^2$. Dividing by $k^2$ for the potential and integrating over this range gives a fraction $O(\gamma_g^2/m_D^2)$ of (5), parametrically smaller than that from $k\sim k_*$ since $\gamma_g\ll k_*$.

The magnetic lifetime also changes when hard partons exchange color. At $q\sim q_c\gg\gamma_g$ the streaming denominators are of order $1/q$ away from a narrow range of velocities nearly perpendicular to $\mathbf q$. One insertion of $\mathcal C$ between two such propagators changes the conductivity by $O(g^2T m_D^2/q^2)$ up to logarithms, including those from this angular region (Sec.~\ref{sec:corr}). The longitudinal contribution in~\eqref{eq:dsigma}, for example, gives $\delta\gamma_q/\gamma_q=0.13\,g^2N_cT/q$. In the static response the HTL action adds only the Debye term $\frac12m_D^2 A_0^2$, and the magnetic loop expansion parameter is $g^2N_cT/q$. Both corrections to the slow relaxation rate are therefore small at $q\sim q_c$.

An additive damping rate of order $\Gamma_A$ for this mode would require $\delta\sigma_q$ of order $g^2T m_D^4/q^4$ in the expansion of $\gamma_q=q^2/\sigma_q$. The finite width $6.64\,g^2N_cT/(24\pi)=2.2\,\Gamma_A$ of transverse plasmons at $q\to0$~\cite{BP90} belongs to a different part of the spectrum, at $\omega\simeq m_D/\sqrt3$. It is the overdamped response at $|\omega|\ll q$ that controls (4).

\subsection{One-gluon exchange and gauge invariance}\label{sec:exchange}

The vanishing symmetrized covariance in~\eqref{eq:uncorr} constrains diffusion. To check the time-ordered response, we expand the Wilson line in Coulomb gauge and evaluate the exchange with the magnetic field,
\begin{equation}\label{eq:B2}
\begin{gathered}
\delta G(t)=g\int_0^t\!dt_1\,f^{abc}\big\langle B_i^a(t)\,A_0^b(t_1)\,B_i^c(0)\big\rangle ,
\end{gathered}
\end{equation}
where $t_1$ is the time of the insertion on the line. A correction to the rate must accumulate over the interval between the two magnetic insertions. If one magnetic leg carries momentum of order $m_D$, the exchange lies within a time of order $1/m_D$ of that endpoint. It renormalizes the insertion at relative order $g$ up to a logarithm. For both legs to remain slow at $t\sim1/\Gamma_A$, the exchanged momentum $k=|\mathbf q-\mathbf q'|$ must be of order $q_c$ or smaller. This region carries only a fraction $O(y_c)$ of (5).

The shift $W_{\mathrm{c}}=W+A_0$ makes the cancellation of the static longitudinal response explicit in Coulomb gauge. Since $D_t A_0=\partial_t A_0$, \eqref{eq:vlasov} gives
\begin{equation}\label{eq:w}
\begin{gathered}
(D_t+\mathbf v\cdot\mathbf D)\,W_{\mathrm{c}}=\partial_tA_0-\mathbf v\cdot\partial_t\mathbf A,\quad \mathbf j=m_D^2\!\int_v\!\mathbf v\,W_{\mathrm{c}} .
\end{gathered}
\end{equation}
The two occurrences of $\mathbf v\cdot\mathbf D A_0$ cancel before the expansion in frequency. In particular, the term $-g\mathbf A\times A_0$ in the electric field produces no net current proportional to $\sigma_q g A_0\times\mathbf A$. For $|\omega|\ll k$ the fluctuating distribution still couples to the spatial field through the streaming term. The part of the quadratic response needed at this order is
\begin{equation*}
\begin{gathered}
W_{\mathrm{c}}^{(2)}(\mathbf x,\mathbf v,t)=-g\int_0^\infty dt'\,
[(\mathbf v\cdot\mathbf A)\times W_{\mathrm{c}}](\mathbf x-\mathbf vt',\mathbf v,t-t') .
\end{gathered}
\end{equation*}
In~\eqref{eq:B2} the hard fluctuation can supply the current on a magnetic leg or the charge entering the screened potential on the line. For $q,q'\sim q_c$ we replace $m_D^2/(m_D^2+k^2)$ by unity in this order-$y_c$ term. Combining the two contributions with the propagators of Sec.~\ref{sec:soft} gives
\begin{equation}\label{eq:vertex}
\begin{gathered}
\delta G(t)=g^2N_c(N_c^2-1)T^2\!\int_{\mathbf q}\!\int_{\mathbf q'}\!\Big[\frac{\mathcal K(\mathbf q,\mathbf q')}{q^2\sigma_{q'}}+\frac{\mathcal K(\mathbf q',\mathbf q)}{q'^2\sigma_q}\Big]\int_0^t\!dt_1\,e^{-\gamma_q(t-t_1)-\gamma_{q'}t_1},
\end{gathered}
\end{equation}
where the angular kernel can be expressed as an integral along the parton trajectory,
\begin{equation}\label{eq:K}
\begin{gathered}
\mathcal K(\mathbf q,\mathbf q')=\operatorname{Re}\int_v\frac{(\mathbf q\times\mathbf v)\cdot(\mathbf q'\times\mathbf v)}{[0^+-i\mathbf v\cdot(\mathbf q-\mathbf q')][0^++i\mathbf v\cdot\mathbf q']}
=2\int_1^\infty\!\!d\tau\,\frac{(\mathbf q\cdot\mathbf c)(\mathbf q'\cdot\mathbf c)}{|\mathbf c|^4},\quad\mathbf c=\mathbf q-\tau\mathbf q'.
\end{gathered}
\end{equation}

We average over the relative azimuth of $\mathbf q$ and $\mathbf q'$ at fixed $\mathbf v$, keeping a positive regulator in both denominators of~\eqref{eq:K}. The denominators depend only on components parallel to $\mathbf v$, whereas the numerator is the scalar product of the perpendicular components. All other factors in~\eqref{eq:vertex} depend only on the magnitudes, so the azimuthal average vanishes for every positive regulator, even at $q=q'$. Equivalently, integrating along the straight trajectory in~\eqref{eq:K} gives a total derivative in the angle $\theta$ between the wave vectors,
\begin{equation*}
\begin{gathered}
\sin\theta\,\mathcal K(\mathbf q,\mathbf q')=
\frac{d}{d\theta}\left[\sin\theta\,\arg(q'-q e^{-i\theta})\right],\quad 0<\theta<\pi .
\end{gathered}
\end{equation*}
The argument is bounded by $\pi$, so both boundary terms vanish. In position space the same cancellation follows from $\langle A_k(\mathbf x)B_i(\mathbf 0)\rangle\propto\epsilon_{kij}x_j$, whose contraction with $v_k$ vanishes on a ray $\mathbf x\parallel\mathbf v$. Including the induced current thus removes the spurious shift $+1.78\,y_c$ in (9) obtained with the bare three-gluon vertex alone.

\emph{Common rotations.} In the opposite limit, a spatially uniform potential $A_0(t)$ is a pure gauge. The time derivatives in~\eqref{eq:w} must then be retained. A gauge transformation removes the potential by rotating the field and the source together. This cancellation tests the Ward identity independently of the small phase space of the long-wavelength potential.

At the order of one exchanged gluon the terms growing as $-\Gamma_A t\,G_0(t)$ can be assigned to the line, the exchange between the line and field, and the field itself. In that order the coefficients are $(1,0,0)$ in Coulomb gauge and $(0,0,1)$ in temporal gauge (Sec.~\ref{sec:temporal}). In a covariant gauge with propagator term $\xi_G K^\mu K^\nu/K^4$, where $K^\mu$ is the four-momentum and $\xi_G$ the gauge parameter, they are $(1+\xi_G,-2\xi_G,\xi_G)$.

To isolate the $\xi_G$ dependence, we average the gauge condition $\partial_\mu A^\mu=\eta$ over a Gaussian function $\eta$ of variance $\xi_G$. To lowest order in $g$ the transformation from Landau gauge has parameter $\Lambda$ with covariance $\langle\Lambda^a\Lambda^b\rangle=\xi_G\delta^{ab}/K^4$. The Faddeev--Popov determinant supplies the Jacobian, so at this order the averages over $\eta$ and the Landau-gauge field factorize. Expanding the rotations at the two ends of the Wilson line and on the two insertions gives the three contributions
\begin{equation}\label{eq:gauge}
\begin{gathered}
\big(-\tfrac12,\,+1,\,-\tfrac12\big)\,g^2N_c\,d(t)\,G_0(t),\quad\delta^{ab}d(t)=\big\langle[\Lambda^a(t,\mathbf 0)-\Lambda^a(0,\mathbf 0)][\Lambda^b(t,\mathbf 0)-\Lambda^b(0,\mathbf 0)]\big\rangle ,
\end{gathered}
\end{equation}
which sum to zero. In real time $d(t)=(\xi_G/4\pi^2)\int_0^\infty dk\,\coth(k/2T)\,(1-\cos kt)/k$. Apart from a cutoff-dependent constant, it grows as $\xi_GTt/(4\pi)$ for $t\gg1/T$ due to $k\sim1/t$. The first term of~\eqref{eq:gauge} gives the spurious line width $\xi_G\Gamma_A$ familiar from quasiparticle damping~\cite{BKS92,Reb92}.

For an explicit check with bare Yang--Mills vertices we sum the field diagrams with two three-gluon vertices, the four-gluon vertex, and the bilinear part of $\mathbf B$ at one or both ends. After symmetrization in $K$ their sum is
\begin{equation}\label{eq:gaugeloop}
\begin{gathered}
g^2N_c\,\frac{\xi_G}{K^4}\,\Big[\tfrac12\widetilde G_0(P+K)+\tfrac12\widetilde G_0(P-K)-\widetilde G_0(P)\Big],
\end{gathered}
\end{equation}
where $P$ is the Euclidean four-momentum of the field and $\widetilde G_0(P)$ the free magnetic correlator in Euclidean momentum space. We verified~\eqref{eq:gaugeloop} in exact rational arithmetic at six momenta for four choices of the gauge parameter on the other propagators. The Fourier transform gives $-\tfrac12g^2N_c\,d(t)\,G_0(t)$. Contracting the momentum of the exchanged gluon with the line--field vertex, including the bilinear part of $\mathbf B$, gives $\widetilde G_0(P+K)-\widetilde G_0(P)$ and hence $+g^2N_c\,d(t)\,G_0(t)$.

Gauge invariance of the HTL effective action extends the Ward identity to the resummed vertices. We verified the identity for the three-gluon HTL vertex at random momenta. For the line, a quadrature with the complete longitudinal self-energy at frequency $10^{-3}m_D$ gives rates of $1.0000$, $2.0000$, and $4.0000$ in units of $\Gamma_A$ for $\xi_G=0$, $1$, and $3$, respectively.

For a static source the screened contribution at $k\sim m_D$ survives the cancellation in~\eqref{eq:gauge}. It gives the separation-independent part of the real-time Wilson-loop decay, which cancels in ratios designed to measure the spatial dependence~\cite{AY00}. In (3) the representation changes at each insertion, so the constant survives in the difference of widths derived in Sec.~\ref{sec:pairs}.

\subsection{Color representations and decay widths}\label{sec:pairs}

The fast potential in~\eqref{eq:slice} is common to all static Wilson lines at the same point. A line in a representation $R$ couples through a Hermitian generator $T_R^a$, and the conjugate line through $-(T_R^a)^*$. For a fundamental quark and its conjugate the sum acts on a color density matrix $\rho$ by $[t^a,\rho]$. In the white-noise limit, $\dot\rho=-[g^2T/(8\pi)][t^a,[t^a,\rho]]$~\cite{Aka15,BE18}, so the trace is conserved while the traceless part decays at $\Gamma_A$.

For coincident lines the total color generator $T_{\mathrm{tot}}^a$ is the sum of the generators acting on the tensor product, including the conjugate signs. With the angular covariance of Sec.~\ref{sec:temporal} in the limit $k_*/m_D\to0$, the ordered exponential gives
\begin{equation*}
\begin{gathered}
\mathbf 1-\frac{g^2T\Delta t}{8\pi}\,T_{\mathrm{tot}}^aT_{\mathrm{tot}}^a
\quad\longrightarrow\quad
\exp\!\left[-\frac{g^2T}{8\pi}\,C_R t\right]\mathbf 1_R
\end{gathered}
\end{equation*}
upon iteration in an irreducible channel $R$ with quadratic Casimir $C_R$ and identity $\mathbf 1_R$. Equivalently, the rotation generators in~\eqref{eq:generator} satisfy $\mathcal J^a\mathcal J^a=-C_R$ there. When the remaining evolution preserves each irreducible channel, the exponential factors out separately in every projection.

Normalizing by the Wilson-line correlator without magnetic insertions cancels the propagation outside the time interval between them. Inside this interval the numerator propagates in a channel of quadratic Casimir $C_{\mathrm{int}}$ and the denominator in the external channel of Casimir $C_{\mathrm{ext}}$. Their ratio contains the factor $e^{-(\Gamma_{\mathrm{int}}-\Gamma_{\mathrm{ext}})t}$, with the difference of channel damping rates in (8) given by
\begin{equation}\label{eq:rule}
\begin{gathered}
\Gamma_{\mathrm{int}}-\Gamma_{\mathrm{ext}}=\frac{g^2T}{8\pi}\,(C_{\mathrm{int}}-C_{\mathrm{ext}}).
\end{gathered}
\end{equation}
Equal Casimirs give no extra decay, whereas for an external singlet the rate is positive in every intermediate nonsinglet channel.

For a single fermion line, both segments transform in the fundamental representation and the common width cancels. A related cancellation occurs in calculations of slow fermion damping~\cite{LS90,Pis93}. Retaining only the internal width in the self-energy gives an apparent infrared cutoff~\cite{Pis93}. At the assumed pole $p_0=E_p-i\gamma_f(p)$ of a fermion with momentum $p$, energy $E_p$, and width $\gamma_f(p)$, the combination $\operatorname{Im}p_0+\gamma_f(p')$ reduces to the width difference $\gamma_f(p')-\gamma_f(p)$ for internal momentum $p'$. With magnetic screening, the self-consistency equation for this pole has no solution in the nonrelativistic regime~\cite{PPS93}. In (1) the external singlet has zero width, so the full adjoint rate $\Gamma_A$ enters the relative decay.

To test the dependence on the color channel, we evolved SU(3) Wilson lines in a Gaussian potential $A_0^a(t)$ with correlation time $0.03/\Gamma_A$. We summed the two generator insertions over their common color index and divided each correlator by the quadratic Casimir of the line and by the corresponding correlator without insertions. For the amplitude of one quark line with both insertions the ratio stays at $1.02(1)$ for $\Gamma_At=0.375$--$2.25$. For the color trace of the density matrix with the same insertions it falls as $0.697(2)$, $0.473(2)$, $0.217(3)$, and $0.101(2)$ at $\Gamma_At=0.375$, $0.75$, $1.5$, and $2.25$, compared with $e^{-\Gamma_At}=0.687$, $0.472$, $0.223$, and $0.105$. For a single adjoint line with adjoint insertions the same cancellation occurs as for the single fundamental line.

For a static source in any nontrivial irreducible representation $R$ of SU($N_c$), the color trace selects the identity outside the insertions. A single magnetic insertion maps the identity to $B_i^bT_R^b$. The commutation relations give
\begin{equation*}
\begin{gathered}
\relax[T_R^a,[T_R^a,T_R^b]]=N_cT_R^b,\quad
\frac{\operatorname{tr}(T_R^a T_R^b)}{\dim R}=\frac{C_R}{N_c^2-1}\delta^{ab}.
\end{gathered}
\end{equation*}
Even if the tensor product contains other nonsinglets, the generators span an adjoint subspace. Since the trace fixes the normalization of both the soft correlator and the hard term in Sec.~\ref{sec:hard}, the static limit of (11) applies with $C_F$ replaced by $C_R$ in $\kappa_0$ and with the same $q_c$.

A local color-singlet operator $B_i^aB_j^a$ is invariant under the fast rotations. For Gaussian overdamped fields the two Wick contractions connecting the insertions give an integrable tail proportional to $G_0(t)^2\propto1/t^2$. In SU(2) a fundamental quark and its conjugate span only a singlet and a triplet. To test a larger Casimir, we project $B_i^aB_j^b$ onto the symmetric traceless color tensor and join two such tensors by a quintet Wilson line. With the quadratic Casimir of the five-dimensional representation $2(2+1)=6$, \eqref{eq:rule} predicts a decay rate from color rotation three times the adjoint rate. Section~\ref{sec:method} gives the corresponding singlet and quintet correlators.

Spatially separated lines sample partially correlated potentials. For a static quark-antiquark pair at separation $r$, we write the complex potential in each channel as $V_R-i\Gamma_R$, so the amplitude decays as $e^{-\Gamma_R t}$. For the singlet and adjoint channels, denoted by $1$ and $8$ as in QCD, the LO differences satisfy~\cite{LPRT07,He26a}
\begin{equation}\label{eq:pairs}
\begin{gathered}
\Gamma_8-\Gamma_1=\Gamma_A\,[1-\phi(m_Dr)],\quad V_8-V_1=\frac{g^2N_c}{8\pi r}\,e^{-m_Dr},\quad \phi(x)=2\!\int_0^\infty\!\frac{dz\,z}{(z^2+1)^2}\Big[1-\frac{\sin zx}{zx}\Big].
\end{gathered}
\end{equation}

For two static adjoint sources separated by $r$, the singlet amplitude decays at the rate $2\Gamma_A\,\phi(m_Dr)$ with $\phi$ given by~\eqref{eq:pairs}. This rate in units of $\Gamma_A$ is $0.02$, $0.61$, and $1.96$ at $m_Dr=0.1$, $1$, and $10$. For a compact singlet, the rotations of the two sources nearly cancel.

A chromomagnetic insertion on a quark-antiquark singlet in QCD produces an octet whose propagation relative to the singlet contributes $e^{-(\Gamma_8-\Gamma_1)t-i(V_8-V_1)t}$. For a compact pair with $m_D r\ll1$ and both splittings small compared with $m_D$, the absolute value $|\Gamma_8-\Gamma_1+i(V_8-V_1)|$ replaces $\Gamma_A$ in the static infrared logarithm. This is the same frequency dependence as in (13). At $m_Dr\ll1$ the ratio $(V_8-V_1)/(\Gamma_8-\Gamma_1)$ approaches $1/(rT)$. For $g=0.1$ and $N_c=N_f=3$ it is $9.9$, $3.2$, $0.90$, and $0.25$ at $rT=0.1$, $0.3$, $1$, and $3$. For $1/T\ll r\ll1/m_D$ the width difference approaches $\Gamma_A$ and sets the correlation time of the chromomagnetic field along the trajectory of the pair. The energy gap becomes important at $r\lesssim1/T$.

At $r\gg1/m_D$ both differences vanish, and the transverse integral $\int dq\,q^3/(q^2+m_G^2)^2$ in the imaginary part of the spin-dependent static potential is sensitive to magnetic screening at $m_G\sim g^2T/\pi$~\cite{BKST26}. In compact quarkonium, a binding-energy splitting well above $\Gamma_A$ instead suppresses the sensitivity to the width. The heavy-quark and quarkonium correlators also differ in the ordering of their Wilson lines~\cite{SY23}. Their orderings coincide in the classical soft limit.

\section{Hard scattering and matching}\label{sec:hard}

The relative color rotation fixes the infrared cutoff in (9). To determine the constant under the logarithm we match the soft correlator to elastic scattering at $m_D\ll q_*\ll T$. At zero external frequency, energy conservation excludes absorption of a single on-shell hard gluon by a static source. The leading cut diagram for hard scattering therefore contains an incoming and an outgoing thermal parton. In Coulomb gauge a physical external gluon has no temporal polarization and decouples from the $A_0$ vertex on the static Wilson line. The gluon scattering amplitude then consists of the exchanged field and the local two-gluon term in $\mathbf B$.

At leading power in $T/m_Q$ a parton of momentum $\mathbf k$ scatters elastically into $\mathbf k'$ with $k'=k$ and $q=|\mathbf k'-\mathbf k|\le2k$. The two on-shell measures $d^3k/[(2\pi)^3 2k]$ and $d^3k'/[(2\pi)^3 2k']$, together with $2\pi\delta(k'-k)$, reduce to $dk\,q\,dq/(16\pi^3)$ after the angular integrations. The spin or polarization sum contributes $4k^2/q^2$ times the angular weight in braces below. Taking the normalized color trace and averaging over the three spatial components gives
\begin{equation}\label{eq:hard}
\begin{gathered}
\kappa_B^{\mathrm{hard}}=\frac{g^4C_F}{12\pi^3}\int_{q_*/2}^\infty\!dk\,k^2\int_{q_*}^{2k}\!\frac{dq}q\,\Big\{2N_c\,f_B(1+f_B)+N_f\Big(2+\frac{q^2}{2k^2}\Big)f_F(1-f_F)\Big\},
\end{gathered}
\end{equation}
where $f_B=(e^{k/T}-1)^{-1}$ and $f_F=(e^{k/T}+1)^{-1}$. The gluon color trace contributes $N_c$, while the sum over quarks and antiquarks compensates the trace factor $1/2$ for each flavor and gives $N_f$.

The real polarization vectors $\mathbf e,\mathbf e'$ are transverse to $\mathbf k,\mathbf k'$, respectively. With $\mathbf q=\mathbf k'-\mathbf k$, the three-gluon vertex gives a spatial current proportional to
\begin{equation*}
\begin{gathered}
\mathbf j_g=-(\mathbf e\cdot\mathbf e')(\mathbf k+\mathbf k')
+2(\mathbf e\cdot\mathbf k')\mathbf e'+2(\mathbf e'\cdot\mathbf k)\mathbf e .
\end{gathered}
\end{equation*}
The curl of the exchanged field interferes with the local term in $B_i$ bilinear in $\mathbf A$. Summing over both physical polarizations of each gluon gives
\begin{equation*}
\begin{gathered}
\frac{q^2}{4k^2}\sum_{\mathbf e,\mathbf e'}
\left|\frac{\mathbf q\times\mathbf j_g}{q^2}+\mathbf e'\times\mathbf e\right|^2=2 .
\end{gathered}
\end{equation*}
Since the gluon weight is independent of the scattering angle, integration over $q$ gives only the logarithm $\ln(2k/q_*)$ after division by the forward weight. For quarks the transverse projection of the Dirac trace gives $(\delta_{ij}-\hat q_i\hat q_j)[k_i k'_j+k_j k'_i+\delta_{ij}q^2/2]/k^2=2+q^2/(2k^2)$. The second term integrates to $1-q_*^2/(4k^2)$ with measure $dq/q$, so division by the forward weight $2$ leaves the extra $1/2$ in the quark contribution.

The averages $\langle\cdots\rangle_B$ and $\langle\cdots\rangle_F$ use the normalized weights proportional to $k^2 f_B(1+f_B)$ and $k^2 f_F(1-f_F)$, respectively. Their normalization integrals over $0<k<\infty$ are $\pi^2T^3/3$ and $\pi^2T^3/6$. Inserting a power of $k/T$ and differentiating with respect to the exponent at zero yields $\langle\ln(k/T)\rangle_B=3/2-\gamma_E+\zeta'(2)/\zeta(2)$ and $\langle\ln(k/T)\rangle_F=\langle\ln(k/T)\rangle_B+\ln2$, with Euler's constant $\gamma_E$ and the Riemann zeta function $\zeta$. Up to terms vanishing with $q_*/T$,
\begin{equation*}
\begin{gathered}
\frac{\kappa_B^{\mathrm{hard}}}{\kappa_0}
=\ln\frac{2T}{q_*}+\frac32-\gamma_E+\frac{\zeta'(2)}{\zeta(2)}
+\frac{N_f}{2N_c+N_f}\left(\ln2+\frac12\right).
\end{gathered}
\end{equation*}
Because of Bose enhancement at small $k$, extending the integrals down to $k=0$ introduces an error of order $q_*/T$ in units of $\kappa_0$. The soft static integral $\int_0^{q_*}dq\,q^2/(q^3+q_c^3)=\frac13\ln[1+(q_*/q_c)^3]$ cancels the dependence on $q_*$ in the matching region $m_D\ll q_*\ll T$. For a moving quark this integral decreases by $\ell(v_Q/v_c)$ at leading power in the velocity, giving (11) after thermal averaging. With Debye screening in the electric channel, the same calculation reproduces the constant $0.0743$ for $N_c=N_f=3$~\cite{CHM08}.

We can also perform the matching across $m_D$ with the full transverse spectrum, including the plasmon poles. The dispersion relation for the retarded propagator gives its convolution with the long-time exponential on the Wilson line,
\begin{equation*}
\begin{gathered}
\int_{-\infty}^{\infty}\!\frac{d\omega}{2\pi}\,
\frac{2\Gamma_A}{\omega^2+\Gamma_A^2}\,
\frac{4Tq^2}{\omega}\operatorname{Im}\Delta_T(\omega,q)
=\frac{4T}{\Gamma_A}\left[1-q^2\Delta_T(i\Gamma_A,q)\right].
\end{gathered}
\end{equation*}
For $q\sim q_c$ the expansion $\Pi_T(i\Gamma_A,q)=\sigma_q\Gamma_A+O(m_D^2\Gamma_A^2/q^2)$ gives $4T/(\gamma_q+\Gamma_A)$ at LO. For $q\gtrsim m_D$, the term $\Gamma_A^2$ in the inverse propagator gives a correction of order $\Gamma_A q_*/m_D^2$ after the momentum integral in units of $\kappa_0$. Since $\Gamma_A/m_D^2$ is of order $1/T$, this term vanishes with $q_*/T$ and leaves the LO constant unchanged.

An independent matching calculation uses the fixed-order QCD result with a transverse mass regulator $m_G$~\cite{BL20}. Subtracting the regulated soft part isolates the same hard contribution as~\eqref{eq:hard}, since
\begin{equation*}
\begin{gathered}
\int_0^{q_*}\!\frac{q^3\,dq}{(q^2+m_G^2)^2}
=\frac12\left[\ln\left(1+\frac{q_*^2}{m_G^2}\right)-\frac{q_*^2}{q_*^2+m_G^2}\right]
=\ln\frac{q_*}{m_G}-\frac12+O(m_G^2/q_*^2).
\end{gathered}
\end{equation*}
Matching the finite part of this integral to (9) at rest gives $m_G=q_c/\sqrt e$. The exponential in (7) produces the same cutoff in the integral without generating a static magnetic mass. In the notation of the magnetic mass prescription, $c_B=\alpha_sN_cT/m_G=\sqrt e\,\alpha_s N_c T/q_c$ with $\alpha_s=g^2/(4\pi)$. For $N_c=3$ this gives $0.757\,g^{2/3}$ with three light flavors and $0.866\,g^{2/3}$ in the pure gauge theory. In the latter case $\kappa_0=(32\pi/9)\alpha_s^2T^3$, and the three lines of (12) retain their logarithms with constants $1.835$, $1.484$, and $0.046$, respectively.

\section{Velocity dependence and thermal averaging}\label{sec:moving}

During a color relaxation time a quark moving along $\mathbf x=\mathbf v_Q t$ travels a distance $v_Q/\Gamma_A$. At $q\sim q_c$ the phase $\mathbf q\cdot\mathbf v_Q t$ can therefore be of order unity even for $v_Q\ll1$. We keep the full phase and expand only the vertices and regular parts of the propagators in $v_Q$. Integrating from $-\infty$ to $\infty$ includes both signs of the phase. At fixed speed, the angular average in (9) is $(\arctan z)/[z(\gamma_q+\Gamma_A)]$, with $z=qv_Q/(\gamma_q+\Gamma_A)$. Subtracting the moving-quark integrand from the static one and setting $x=q/q_c$, $u=v_Q/v_c$ yields (10). The subtraction falls as $u^2/(3x^5)$, so the upper limit can be extended to infinity.

For $u\ll1$ the leading term is $(u^2/3)\int_0^\infty dx\,x^4/(1+x^3)^3=2\pi u^2/(81\sqrt3)$. For $u\gg1$ the dominant wave numbers are of order $q_c\sqrt u$. With $\hat{\mathbf v}_Q=\mathbf v_Q/v_Q$ denoting the direction of motion, we fix $\mu=|\hat{\mathbf q}\cdot\hat{\mathbf v}_Q|>0$ and neglect $\Gamma_A$ in this region, obtaining
\begin{equation*}
\begin{gathered}
\int_0^{q_*}\!\frac{q^3\,dq}{q^4+(\pi m_D^2 v_Q\mu/4)^2}
\simeq\ln\frac{q_*}{m_D\sqrt{\pi v_Q\mu/4}} .
\end{gathered}
\end{equation*}
Since the angular region $\mu\lesssim1/u$ shrinks to zero measure and $\int_0^1d\mu\,\ln\mu=-1$, we obtain $\ell(u)\simeq(\ln u-1)/2$ and $q_ce^{\ell(u)}\simeq m_D\sqrt{\pi v_Q/(4e)}$. Evaluating the full integral at $u=1$, $3$, and $10$ gives $0.04048$, $0.22569$, and $0.68526$.

The Maxwell average in (11) is
\begin{equation*}
\begin{gathered}
\langle\ell\rangle=4\pi\left(\frac{m_Q}{2\pi T}\right)^{3/2}
\int_0^\infty\!dv_Q\,v_Q^2e^{-m_Qv_Q^2/(2T)}\ell(v_Q/v_c).
\end{gathered}
\end{equation*}
The moments $\langle v_Q^2\rangle=3T/m_Q$ and $\langle\ln(v_Q\sqrt{m_Q/T})\rangle=1-(\gamma_E+\ln2)/2$ determine the two limiting forms,
\begin{equation}\label{eq:thermal}
\begin{gathered}
\langle\ell\rangle\simeq
\begin{cases}
\displaystyle\frac{2\pi}{27\sqrt3}\frac{T}{m_Qv_c^2}, & m_Q\gg T/v_c^2,\\[4pt]
\displaystyle\frac14\left(\ln\frac{T}{2m_Qv_c^2}-\gamma_E\right), & T\ll m_Q\ll T/v_c^2 .
\end{cases}
\end{gathered}
\end{equation}
In the first line of~\eqref{eq:thermal}, $2\pi/(27\sqrt3)\simeq0.134$ and $1/v_c^2\simeq19\,g^{-4/3}$ for $N_c=N_f=3$. Thus the expansion in $T/m_Q$ is nonuniform in $g$. At fixed large $m_Q/T$, decreasing $g$ eventually takes the thermal average into the second regime, where motion sets the cutoff.

This change of regime determines the slope in Fig.~2(b). Differentiating (11) at fixed $m_Q/T$ and using $m_Qv_c^2/T\propto g^{4/3}$ gives
\begin{equation*}
\begin{gathered}
\frac{d(\bar\kappa_B/\kappa_0)}{d\ln(1/g)}
=\frac43\left[1+\frac{d\langle\ell\rangle}{d\ln(m_Qv_c^2/T)}\right].
\end{gathered}
\end{equation*}
For $N_c=N_f=3$ the slope reaches its midpoint $7/6$ at $m_Q=0.31451\,T/v_c^2\simeq5.97\,g^{-4/3}T$, where the root-mean-square speed is $\langle v_Q^2\rangle^{1/2}=\sqrt{3T/m_Q}=3.1\,v_c$. A second estimate of the crossover follows by comparing the static approximation with the result for a moving quark without color relaxation. Both exceed the full result by the same amount at $m_Q=5.3\,g^{-4/3}T$.

When the root-mean-square speed equals $v_c$ at $m_Q=3T/v_c^2\simeq57\,g^{-4/3}T$, the correction is $\langle\ell\rangle=0.04$ and the slope is $1.29$. At smaller masses the reduction of $\bar\kappa_B$ relative to the static value grows. For $m_Q/T=30$ and $10$ it is $14\%$ and $17\%$ at $g=0.01$, $8.5\%$ and $12.8\%$ at $g=0.1$, and $6\%$ and $10\%$ at $g=0.3$.

\emph{Accuracy of the velocity expansion.} The momentum relaxation time, of order $m_Q/(g^4T^2)$ up to a logarithm, is much longer than the correlation time of the chromomagnetic field along the quark trajectory. We can therefore approximate the trajectory by a straight line. At thermal velocities the recoil energy $q^2/(2m_Q)$ is small compared with the Doppler shift $q\sqrt{T/m_Q}$ for $q\lesssim T$. Near $v_Q\sim v_c$, the spatial coupling $\mathbf v_Q\cdot\mathbf A$ on the Wilson line enters at relative order $v_Q$ up to logarithms. For $v_Q\gg v_c$ the leading cutoff is independent of $\Gamma_A$.

For $v_c\ll v_Q\ll1$, terms of order $v_Q^2\ln(1/g)$ can shift the logarithmic slope at fixed finite $m_Q/T$. The transformation to the rest frame, corrections to the hard scattering amplitudes, and Thomas precession~\cite{KDCJ26a} enter at relative order $T/m_Q$ for thermal velocities. The first correction in powers of $v_Q$ comes from transverse HTL dispersion and replaces $\ell$ by $\ell+v_Q/2$ in (11). Its thermal average $\langle v_Q\rangle/2=\sqrt{2T/(\pi m_Q)}$ reduces $\bar\kappa_B/\kappa_0$ by $0.25$ and $0.15$ at $m_Q/T=10$ and $30$, respectively, or $5\%$ and $3\%$ of the static LO value at $g=0.1$.

The ranges $g=1$--$2.5$ and $T=0.2$--$0.5$~GeV lie outside the weak-coupling hierarchy, but a comparison of scales illustrates the role of the quark mass. For charm and bottom masses of $1.5$ and $4.8$~GeV, respectively, the root-mean-square speeds in units of $v_c$ are $1.5$--$4.4$ and $0.8$--$2.4$. The nonrelativistic root-mean-square speed $\sqrt{3T/m_Q}$ for charm reaches $0.77$ at $T=0.3$~GeV. For bottom, the mass is $1.6$--$14$ times $6\,g^{-4/3}T$. Extrapolating (11) to this range for bottom gives a reduction of $0.03$--$0.15$ in $\bar\kappa_B/\kappa_0$ due to motion relative to the static limit, and $0.30$--$0.71$ due to color relaxation relative to motion alone. For charm at $T=0.2$~GeV the corresponding reductions are $0.08$--$0.18$ and $0.27$--$0.47$.

The second line of (12) reproduces the leading spin relaxation logarithm from scattering at $gT<q<T$ for a thermal heavy quark~\cite{HHKSY22}. In the momentum diffusion problem the transverse electric force $-\partial_t\mathbf A$ at frequency $\mathbf q\cdot\mathbf v_Q$ is comparable to $\mathbf v_Q\times\mathbf B$~\cite{MT05}. The static mass expansion gives a magnetic contribution $\frac23\langle v_Q^2\rangle\kappa_B$~\cite{BL20}. For the magnetic term alone, weighting the correlator by $v_Q^2$ would replace $\langle\ell\rangle$ by $\langle v_Q^2\ell\rangle/\langle v_Q^2\rangle$, equal asymptotically to $\frac53\langle\ell\rangle$ in the first regime of~\eqref{eq:thermal} and to $\langle\ell\rangle+\frac16$ in the second. Spin relaxation uses the unweighted average derived in Sec.~\ref{sec:spectrum}.

For a static charge in QED the adjoint representation is trivial and the magnetic correlator reduces to $G_0(t)$. For $q\lesssim\alpha^2T\ln(1/\alpha)$, with $\alpha$ the fine-structure constant, the wavelength exceeds the electron mean free path. The conductivity becomes independent of $q$, giving $\gamma_q\propto q^2$ and a convergent infrared integral $\int d^3q/\gamma_q$.

\section{First corrections}\label{sec:corr}

At $q\sim q_c$ the first corrections from transverse dispersion and from collisions among hard partons enter at the same order. Their respective expansion parameters $q^2/m_D^2$ and $g^2T/q$ both scale as $y_c$ by~\eqref{eq:yc}. The shift $\delta$ in the static logarithm $\ln(q_*/q_c)$ in (9) changes $\kappa_B$ by $\kappa_0\delta$. Table~\ref{tab:corr} separates the contributions at this order and gives the sizes of the higher-order terms.

\begin{table}[ht]
\caption{Corrections to the static logarithm in (9), with $y_c$ and $L$ defined in~\eqref{eq:yc}. Individual contributions depend on the gauge. We evaluate the magnetic self-interaction in Coulomb gauge and give only the logarithmic terms for color exchange, where multiple collisions enter at the same order as the one-loop constant.}\label{tab:corr}
\begin{ruledtabular}
\begin{tabular}{lll}
Contribution & Shift in $\kappa_B/\kappa_0$ & Approximation or origin\\
\hline
Color exchange among hard partons & $y_c\,(-2.61\,L^2+8.75\,L)$ & logarithmic terms\\
Remaining color exchange contribution & $O(y_c)$ up to powers of $\ln L$ & one loop only\\
Transverse dispersion & $-1.31\,y_c$ & first order in $q^2/m_D^2$\\
Magnetic self-interaction & $+4.88\,y_c$ & one loop, \eqref{eq:mag}\\
Gluon exchange between line and magnetic field & $0$ at order $y_c$, $O(g\ln\frac1g)$ & Secs.~\ref{sec:noise} and~\ref{sec:exchange}\\
\shortstack[l]{Finite correlation time of the screened potential,\\ $\mathbf B$ vertex at $m_D$ and three-$A_0$ vertex} & $O(g\ln\frac1g)$ & power counting only\\
Ultrasoft magnetic modes ($q\lesssim g^2T$) & $O(g^2)$ & nonperturbative\\
\end{tabular}
\end{ruledtabular}
\end{table}

\emph{Dispersion.} Retaining the subleading frequency term $m_D^2\omega^2/q^2$ in the transverse HTL inverse propagator $q^2+m_D^2\omega^2/q^2-i\pi m_D^2\omega/(4q)$ shifts $\ln(q_*/q_c)$ at first order by $\delta=-(16/\pi^2)I_1y_c=-1.307\,y_c$, where $I_1=\int_0^\infty dx\,x^4/(1+x^3)^2=4\pi/(9\sqrt3)$. Direct numerical integration over the full HTL Landau cut yields $\delta=-1.09\times10^{-4}$, $-4.92\times10^{-4}$, $-2.16\times10^{-3}$, and $-8.8\times10^{-3}$ at $\Gamma_A/m_D=10^{-6},10^{-5},10^{-4}$, and $10^{-3}$, consistent with the asymptotic estimate $-1.307\,y_c+2.4\,\Gamma_A/m_D$.

\emph{Color exchange among hard partons.} Partons moving nearly parallel to the wave fronts, $|\mathbf v\cdot\hat{\mathbf q}|\ll1$, sustain the current of a slow magnetic mode. Exchange of soft gluons with $q\lesssim k\lesssim m_D$ randomizes their color, reducing $\sigma_q$ and hence the magnetic relaxation time. The corresponding collision operator is~\cite{Bodeker98,ASY99a,BI02}
\begin{equation}\label{eq:coll}
\begin{gathered}
\mathcal C[W](\mathbf v)=\int_{v'}\mathcal W(\mathbf v,\mathbf v')\,[W(\mathbf v)-W(\mathbf v')],\\
\mathcal W(\mathbf v,\mathbf v')=\frac{g^2N_cm_D^2T}2\int\!\frac{d^3k\,d\omega}{(2\pi)^2}\,\delta(\omega-\mathbf v\cdot\mathbf k)\,\delta(\omega-\mathbf v'\cdot\mathbf k)\,\big|\Delta_L-(\hat{\mathbf k}\times\mathbf v)\cdot(\hat{\mathbf k}\times\mathbf v')\Delta_T\big|^2,
\end{gathered}
\end{equation}
where the HTL-resummed propagators are $\Delta_L=(k^2+\Pi_L)^{-1}$ and $\Delta_T=(k^2-\omega^2+\Pi_T)^{-1}$ ($\hat{\mathbf k}=\mathbf k/k$). Expanding the conductivity to first order in $\mathcal C$ gives
\begin{equation}\label{eq:dsigma}
\begin{gathered}
\frac{\delta\sigma_q}{\sigma_q}=-\frac{\delta\gamma_q}{\gamma_q}=-\frac{g^2N_cT}{\pi^2q}\int_{\sim q}^\infty\!\frac{dk}k\,\mathcal R(k),\quad \mathcal R(k)\;\overset{k\ll m_D}{\longrightarrow}\;2\ln\frac{m_D}k+\frac14+\ln\frac\pi8 .
\end{gathered}
\end{equation}
In the dimensionless kernel $\mathcal R(k)$ the loss term contributes unity, whereas the gain term produces the collinear logarithm $2\ln(m_D/k)$ when two hard partons moving along the wave fronts exchange a soft transverse gluon with $\mathbf k$ nearly parallel to $\mathbf q$. Landau damping of the exchanged gluon cuts off the angular integral at angles of order $k^2/m_D^2$. At $k\ll m_D$ the longitudinal contribution and its interference with transverse exchange are suppressed by $k^2/m_D^2$ and $(k^2/m_D^2)\ln(m_D/k)$, respectively.

In the collinear region $k>q$ the two magnetic modes have wave numbers $k$ and $k-q$. As $k$ approaches $q$ their joint decay with the source color, at rate $\gamma_k+\gamma_{k-q}+\Gamma_A$, modifies the weight of the logarithm to
\begin{equation}\label{eq:weight}
\begin{gathered}
h(k,q)=\frac{2(k-q)(k^3+q_c^3)}{k\,[k^3+(k-q)^3+q_c^3]},\quad k>q,
\end{gathered}
\end{equation}
which tends to unity for $k\gg q$. Inserting~\eqref{eq:weight} in the collinear contribution gives the correction to (9),
\begin{equation}\label{eq:delta}
\begin{gathered}
\delta=-\frac{32}{\pi^2}y_c\,[I_1L^2+a_1L+\dots]=y_c\,[-2.614\,L^2+8.748\,L+\dots],\quad a_1=\big(\tfrac14+\ln\tfrac\pi8\big)I_1-2I_2+2I_3=-2.698,
\end{gathered}
\end{equation}
with $I_2=\int_0^\infty dx\,x^4\ln x/(1+x^3)^2=0.8905$ and $I_3=\int_0^\infty dx\,\frac{x^4}{(1+x^3)^2}\int_x^\infty\frac{dz}z\,[h(zq_c,xq_c)-1]=-0.1826$. While the $L^2$ term comes from $q\ll k\ll m_D$, the single logarithm also samples the weight near $k=q$ through $I_3$.

\emph{Multiple collisions.} The term independent of $L$ in the one-loop collision diagrams is $-12.2\,y_c$. For $|\mathbf v\cdot\mathbf q|\lesssim\gamma_g$, hard partons exchange color at a rate $\gamma_g\simeq2L\,\Gamma_A$ comparable to or greater than the rate at which they lose phase coherence with the magnetic mode. Repeated collisions then contribute at the same order as the one-loop constant. Determining this contribution, including any dependence on $\ln L$, requires resumming $\mathcal C$ in this angular region.

\emph{Magnetic self-interaction.} The static distribution of the slow magnetic field is that of three-dimensional Yang--Mills theory. For the one-loop correction in Coulomb gauge we define dimensionless momenta $\tilde{\mathbf q}=\mathbf q/q_c$, $\tilde{\mathbf k}=\mathbf k/q_c$, and $\tilde{\mathbf p}=\tilde{\mathbf q}-\tilde{\mathbf k}$, with magnitudes $\tilde q,\tilde k,\tilde p$ and measure $\int_{\tilde{\mathbf k}}=\int d^3\tilde k/(2\pi)^3$. The unit normal $\hat{\mathbf n}$ points along $\tilde{\mathbf k}\times\tilde{\mathbf p}$. For each ordered pair, $\mathbf u_{kq}$ denotes the unit vector along the projection of $\tilde{\mathbf q}$ perpendicular to $\tilde{\mathbf k}$, and similarly for the other pairs. With $\mathcal Q_{im}=\epsilon_{imr}\tilde q_r$ representing the curl, we obtain
\begin{equation}\label{eq:mag}
\begin{gathered}
\delta_{\mathrm{mag}}=32\,y_c\bigg\{\int_0^\infty\!\!d\tilde q\,\tilde q\Big[\frac{1}{8(1+\tilde q^3)}-\frac{11}{64(1+\tilde q^3)^2}\Big]
+\frac14\int_0^\infty\!\!d\tilde q\,\tilde q^2\!\int_{\tilde{\mathbf k}}
\frac{\mathcal S\cdot\big(\mathcal S+\frac{2\tilde q}{1+\tilde q^3}\mathcal H\big)}
{\tilde k^2\tilde p^2(1+\tilde k^3+\tilde p^3)}\bigg\},\\
\mathcal S_{mjl}=\epsilon_{mjl}+\frac{2\tilde q}{1+\tilde q^3}\mathcal Y_{mjl},\quad
\mathcal Y_{mjl}=\mathcal Q_{jm}\tilde k_l-\mathcal Q_{lm}\tilde p_j-\delta_{jl}\mathcal Q_{im}\tilde k_i,\\
\mathcal H_{mjl}=\frac{\mathcal Q_{im}}{|\tilde{\mathbf k}\times\tilde{\mathbf p}|}
\big\{\tilde k^3[\mathcal T(\mathbf u_{kq})+\mathcal T(\mathbf u_{qk})]-\tilde p^3[\mathcal T(\mathbf u_{pq})+\mathcal T(\mathbf u_{qp})]\big\}_{ijl},\\
\mathcal T_{ijl}(\mathbf u)=u_i u_j u_l+u_i\hat n_j\hat n_l+\hat n_i u_j\hat n_l+\hat n_i\hat n_j u_l .
\end{gathered}
\end{equation}
The dot contracts the spatial indices $m,j,l$ after transverse projection of $j$ and $l$ with respect to $\tilde{\mathbf k}$ and $\tilde{\mathbf p}$, respectively. In the first integral the static self-energy contributes $11/64$, while mixing of the curl with the bilinear term in $\mathbf B$ gives $\frac12\int_{\tilde{\mathbf k}}\epsilon\cdot\mathcal Y/(\tilde k^2\tilde p^2)|_{\tilde q=1}=-7/64$. Twice their sum gives $1/8$. In the second integral $\mathcal Y$ comes from the static three-gluon vertex and $\mathcal H$ from the hard partons. We include the square of $\mathcal H$ in color exchange, leaving the interference term in~\eqref{eq:mag}. The full integrand vanishes in a uniform background, as required by the Ward identity. Together the integrals give $(2.620+2.264)y_c\simeq4.88\,y_c$ in Coulomb gauge. The gauge-invariant correction at this order combines the magnetic, dispersion, exchange, and Wilson-line terms.

\begin{figure}[t]
\includegraphics{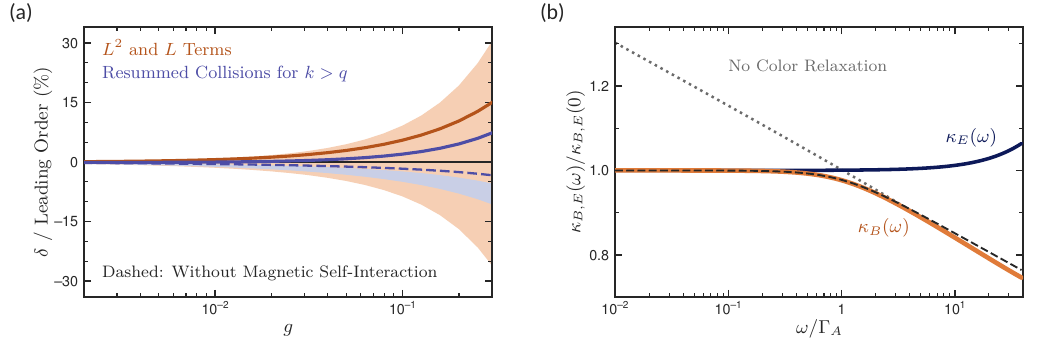}
\caption{(a) Percentage correction to the static LO value of $\kappa_B$ for $N_c=N_f=3$. The brown curve retains the $L^2$ and $L$ terms in~\eqref{eq:delta}. The blue curves resum $\mathcal C$ for $k>q$ and include the remaining one-loop terms with (solid) or without (dashed) the magnetic self-interaction. Blue shading shows the variation from moving the lower limit between $q/2$ and $2q$ for collisions and dispersion alone. Orange shading reproduces the band in Fig.~2(a). (b) Spectra for a static quark at $g=0.1$. Both magnetic curves and the black dashed line from (13) are normalized to the same $\kappa_B$ calculated with color relaxation. The electric spectrum is normalized to $\kappa_E$.}\label{fig:corr}
\end{figure}

\emph{Estimate of the static correction.} At $g=0.1$ the LO value of $\kappa_B/\kappa_0$ is $5.17$, with $y_c=0.039$ and $L=1.62$. The $L^2$ and $L$ terms contribute $-0.27$ and $+0.55$, respectively, with the single logarithm larger in magnitude for $L<3.35$, or $g>6\times10^{-4}$. Figure~\ref{fig:corr}(a) compares this logarithmic approximation with a resummation of $\mathcal C$ for $k>q$ that includes the remaining one-loop terms, with and without the magnetic self-interaction. For collisions and dispersion alone we also vary the lower limit on $k$ between $q/2$ and $2q$. These estimates span $\delta\in[-0.26,+0.28]$ at $g=0.1$ and $[-0.39,+0.55]$ at $g=0.3$.

For the band in Fig.~2(a) we extend the range on either side by $1.9\,g$, using the NLO shift in $\kappa_E$~\cite{CHM08b} as an estimate of the uncalculated $O(g)$ terms. The band spans $[-1.5\%,+0.8\%]$ of LO at $g=0.01$, $\pm9\%$ at $g=0.1$, and $[-26\%,+30\%]$ at $g=0.3$. With the NLO value of $\kappa_E$ in the denominator, the corresponding ranges of $\kappa_B/\kappa_E$ are $1.73$--$1.77$, $1.84$--$2.20$, and $1.5$--$2.6$, compared with $1.76$, $2.17$, and $2.90$ at LO.

\emph{Comparison with classical lattice theories.} The first correction depends on the hard degrees of freedom. With the auxiliary HTL field $W$ (Sec.~\ref{sec:htl}), the excess of $\kappa_B(t)/\kappa_0$ over the LO lattice prediction at the same time is $0.10$--$0.18$ times $N_cg^2T/q_c$. In pure gauge theory (Sec.~\ref{sec:lattice}) the excess over the real-time HTL calculation in Table~\ref{tab:purekappa} is $0.057$--$0.070$ times $N_cg^2T/q_c$.

The $50$ velocity directions used to discretize $W$ cut off the collinear region responsible for the continuum $L^2$ term, which contributes $-5\%$ of LO in QCD at $g=0.1$. Damping the multipoles $l\ge2$ at rates of at least $0.0205/a$, compared with $\Gamma_A=0.003/a$--$0.021/a$, also masks color exchange among the hard partons. In addition, the lattice calculation includes an estimate of the contribution from hard gauge modes (Sec.~\ref{sec:htlres}). At $g=0.3$ the QCD value $N_cg^2T/q_c=2.6$ exceeds the range covered by these simulations. The dependence on the color relaxation rate of the source provides a more direct comparison between the two classical theories.

\section{Frequency dependence and spin relaxation}\label{sec:spectrum}

For a static quark we define the symmetrized spectrum $\kappa_B(\omega)$ by inserting $e^{i\omega t}$ into (1). At $|\omega|\ll m_D$ the hard part is independent of $\omega$ to LO. The soft part follows from (9) by replacing the static denominator by $\gamma_q+\Gamma_A-i\omega$. Integrating over $q$ gives
\begin{equation}\label{eq:softfreq}
\begin{gathered}
\kappa_B^{\mathrm{soft}}(\omega)=\frac{\kappa_0}{3}\operatorname{Re}\ln\left(1+\frac{4q_*^3}{\pi m_D^2(\Gamma_A-i\omega)}\right).
\end{gathered}
\end{equation}
For $m_D\ll q_*\ll T$, subtracting the zero-frequency value eliminates $q_*$ to LO and gives (13). For $\Gamma_A\ll|\omega|\ll m_D$, the real part of the logarithm in~\eqref{eq:softfreq} depends on $\Gamma_A$ through $-\frac12\ln[1+(\Gamma_A/\omega)^2]$. The absence of a linear term explains why a single longitudinal exchange at fixed frequency cannot reproduce the crossover. Direct integration over the full HTL Landau cut changes the logarithmic difference in (13) by less than $4\times10^{-4}$ for $0.3\le\omega/\Gamma_A\le30$ at $\Gamma_A/m_D=10^{-6}$. At $g=0.1$ the differences are $3\%$ and $7\%$ for $\omega=\Gamma_A$ and $10\,\Gamma_A$ [Fig.~\ref{fig:corr}(b)]. For $v_c\ll v_Q\ll1$ the dominant scale instead follows from $qv_Q$ at $q\sim m_D\sqrt{v_Q}$, giving a frequency of order $m_Dv_Q^{3/2}$.

For comparison with real-time simulations, we define $\kappa_B(t)$ as the integral of the chromomagnetic correlator in (1) from $-t$ to $t$. Integrating the long-time tail in (4) with the exponential in (7) gives
\begin{equation}\label{eq:kt}
\begin{gathered}
\kappa_B(t)=\kappa_B-\frac{\kappa_0}{3}E_1(\Gamma_A t),\quad t\gg1/m_D,\quad
E_1(x)=\int_x^\infty\!\frac{e^{-z}}{z}\,dz ,
\end{gathered}
\end{equation}
where $E_1$ is the exponential integral. At fixed lattice spacing, $\kappa_B(t=0)=0$ and $\kappa_B(t)$ approaches $\kappa_B(\omega=0)=\kappa_B$ as $t\to\infty$. The rate $\Gamma_A$ sets both the time scale for saturation and the frequency scale in (13), which we compare with the lattice spectrum in Sec.~\ref{sec:aak}.

At leading order in the inverse mass the Pauli coupling is $-g\boldsymbol\sigma\cdot\mathbf B/(2m_Q)$, with $\boldsymbol\sigma$ the Pauli matrices. The chromomagnetic matching coefficient is unity at tree level, with corrections starting at $g^2$ up to logarithms~\cite{Lai21}. For $m_Q/T$ growing as a power of $1/g$, these logarithms leave the correction parametrically small. With $\boldsymbol\Omega=-g\mathbf B/m_Q$ the spin satisfies $\dot{\mathbf S}=\boldsymbol\Omega\times\mathbf S$. Isotropy and the vector triple product give
\begin{equation*}
\begin{gathered}
\big\langle\boldsymbol\Omega(t)\times[\boldsymbol\Omega(0)\times\mathbf S]\big\rangle
=-\frac23\big\langle\boldsymbol\Omega(t)\cdot\boldsymbol\Omega(0)\big\rangle\mathbf S .
\end{gathered}
\end{equation*}
Here the color average includes the parallel transport and normalized trace of (1). Because the symmetrized correlator is even in time, replacing its integral over $t>0$ by half the integral over the real axis changes $2/3$ to $1/3$. The decay rate is therefore $\kappa_B/m_Q^2$ for a static quark, consistent with the Kubo formula for the spin relaxation rate~\cite{HHKSY22} and a susceptibility of $1/(4T)$ per spin-$1/2$ particle.

After a sudden polarization, the instantaneous relaxation rate $\kappa_B(t)/m_Q^2$ of a static quark approaches its asymptotic value on the scale $1/\Gamma_A\simeq8.4/(g^2T)$ for $N_c=3$, well before the spin relaxes. For a moving quark the chromomagnetic correlator depends on the direction of motion. Since momentum equilibrates faster than spin by a factor of order $m_Q/T$, thermal averaging restores isotropy and gives the rate $\bar\kappa_B/m_Q^2$.

\section{Classical SU(2) gauge theory on the lattice}\label{sec:lattice}

\subsection{Lattice ensembles and color observables}\label{sec:method}

Both magnetic relaxation and the loss of color coherence contribute to the decay of $G(t)$. On each gauge configuration we can change the color representation of the operator or displace the source from the magnetic insertions. The former tests the Casimir dependence in (8), while the latter tests whether the field rotates with the source.

We simulated classical SU(2) gauge theory in temporal gauge on periodic cubic lattices of spacing $a$, with inverse coupling $\beta_L=4/(g^2Ta)$. To prepare equilibrium configurations we alternated heat-bath updates of the links with sampling the chromoelectric field from a Gaussian distribution subject to Gauss's law. We evolved the Kogut--Susskind Hamiltonian with a symplectic leapfrog integrator at time step $0.1a$ in single precision.

In this theory, gauge modes with momenta of order $1/a$ act as hard thermal partons~\cite{LPT07,LMPT09} and generate a Debye mass $m_D^2=4.04/(\beta_La^2)$. Their group velocities are below unity because of lattice dispersion. This increases $\gamma_q$ by a factor $1.48$ and reduces the coefficient in (4) by a factor $0.68$. Calculating the color relaxation rate of the static source with lattice propagators gives $\Gamma_A^{\mathrm{LO}}$ equal to $1.8$--$1.9$ times $g^2N_cT/(8\pi)$. We define $q_c$ in this section by $\gamma_{q_c}=\Gamma_A^{\mathrm{LO}}$ with the lattice dispersion. Matching $N_cg^2T/q_c$ to its continuum value $5.77\,g^{2/3}$ in three-flavor QCD assigns $g=0.36,0.26,0.18$, and $0.13$ to $\beta_L=16,32,64$, and $128$, respectively (Table~\ref{tab:lattice}).

\begin{table}[b]
\caption{Pure gauge ensembles with $N_{\mathrm{tr}}$ trajectories of duration $t_{\mathrm{tr}}$ in $3,6,10$, and $16$ independent streams, respectively. The three rates, in units of $\Gamma_A^{\mathrm{LO}}$, are extracted from Wilson loops and displaced sources, the ratio for a single magnetic insertion at each end, and the ratio for a bilinear in the quintet. We divide the quintet rate by three and give $\kappa_{B,E}$ in units of $\kappa_0$. Here $\kappa_B$ is integrated to $t=2.2/\Gamma_A^{\mathrm{LO}}$ at step $0.1a$. The last column compares $\kappa_E$ with the classical lattice fit~\cite{LMPT09}. Errors are statistical except for the static source, where they also include the spread over two estimators and two separations with $3.9\le rm_D\le6.1$.}\label{tab:lattice}
\begin{ruledtabular}
\begin{tabular}{ccccccccccc}
$\beta_L$ & sites & $N_{\mathrm{tr}}\times t_{\mathrm{tr}}/a$ & $am_D$ & $a\Gamma_A^{\mathrm{LO}}$ & $N_cg^2T/q_c$ & \shortstack{static\\source} & \shortstack{single\\insertion} & quintet$/3$ & $\kappa_B$ & $\kappa_E$ \,/\, fit\\
\hline
$16$ & $96^3$ & $47\times500$ & $0.503$ & $0.0381$ & $2.9$ & $1.43(15)$ & $1.13(3)$ & $1.161(3)$ & $2.351(1)$ & $5.314(8)$\,/\,$5.234$\\
$32$ & $128^3$ & $71\times1000$ & $0.356$ & $0.0184$ & $2.3$ & $1.26(4)$ & $1.12(3)$ & $1.168(6)$ & $2.632(1)$ & $5.628(5)$\,/\,$5.582$\\
$64$ & $192^3$ & $46\times1998$ & $0.251$ & $0.00894$ & $1.9$ & $1.17(2)$ & $1.16(4)$ & $1.117(11)$ & $2.921(2)$ & $6.07(2)$\,/\,$6.00$\\
$128$ & $256^3$ & $51\times3600$ & $0.178$ & $0.00440$ & $1.5$ & $1.135(10)$ & $1.15(13)$ & $1.08(4)$ & $3.205(5)$ & $6.49(4)$\,/\,$6.48$\\
\end{tabular}
\end{ruledtabular}
\end{table}

The relative energy drift is $3\times10^{-5}$ and decreases quadratically with the time step. Violations of Gauss's law at trajectory endpoints are below $2\times10^{-5}$. Time reversal and gauge invariance of the correlators hold to machine precision. The analytical lattice forces agree with numerical derivatives of the Hamiltonian. An independent implementation reproduces the evolved gauge fields after $20$ leapfrog steps, the clover field strength, and the links after gradient flow to $10^{-14}$.

At all four couplings the equilibrium plaquette agrees with three-dimensional SU(2) lattice results~\cite{Teper98} within $1.5$ standard deviations. The LO width of a static pair reproduces the lattice integrals in~\cite{LPT07}, and $\kappa_E$ agrees with the classical lattice fit~\cite{LMPT09} within $1.5\%$ (Table~\ref{tab:lattice}). At $\beta_L=16$, reducing the volume or halving the time step shifts the decay rates by at most $2\%$.

We measure $B_i^a$ using the clover average of four plaquettes at each site. To extract decay rates, we smear the fields by spatial gradient flow to time $s$, corresponding to a radius $\sqrt{8s}$, and apply a temporal Gaussian filter of width approximately $1.5/m_D$. For the decay rates in the figures and Table~\ref{tab:lattice} we use $s m_D^2\simeq1$, except at $\beta_L=128$ where $s m_D^2\simeq0.5$. For $\kappa_B$, $\kappa_E$, and the spectrum in Fig.~\ref{fig:S1}(c) we use clover fields without smearing or temporal filtering. Since the temporal Wilson lines are unity in this gauge, we use the following gauge-invariant correlators to separate the evolution of the source from that of the field.

In the local correlator $G(t)=\langle B_i^a(t)B_i^a(0)\rangle$ the static adjoint source coincides with the magnetic insertions. In $G_r(t)$ we displace the source by $r$ and connect each insertion to it by a spatial Wilson line constructed from the links after gradient flow.

The adjoint Wilson loop $P_r(t)$ joins two static sources a distance $r$ apart by the same spatial lines, with $P_r(0)=1$ and $G_r(0)=G(0)$. At $r\gg1/m_D$, the time dependence of the spatial Wilson lines contributes a common factor $S_r$. If the source rotates independently of the field, $P_r=\langle U_A\rangle^2S_r$, $G=\langle U_A\rangle G_0$, and $G_r=\langle U_A\rangle S_rG_0$. Thus $G_r/G=S_r$, so $GP_r/G_r$ isolates the temporal factor $\langle U_A\rangle^2$ and $(GG_r/P_r)^{1/2}$ gives the magnetic correlator $G_0$. If the field rotated with the local source, we would instead have $G=G_0$ and $G_r=G_0P_r$.

For Table~\ref{tab:lattice} we extract the color relaxation rate of the static source from $P_r$ and $GP_r/G_r$ at two separations with $3.9\le rm_D\le6.1$, including the LO correction for finite $r$. Figure~\ref{fig:pure}(a) uses the lattice prediction $\Gamma_A^{\mathrm{LO}}$. For Figs.~3(a) and~\ref{fig:pure}(b) we instead fix $\Gamma_A$ from the loops alone. At each separation we fit $-\tfrac12\ln P_r$ over $0.5\le\Gamma_A^{\mathrm{LO}}t\le1.25$ with equal weights, subtract the LO slope from the spatial lines, and divide by the LO finite-separation factor. Averaging the two corrected slopes gives the factors used to rescale time in the figures, $\Gamma_A/\Gamma_A^{\mathrm{LO}}=1.2585$, $1.1852$, and $1.1266$ for $\beta_L=32$, $64$, and $128$, respectively.

\emph{Operators bilinear in the magnetic field.} At each site we decompose $B_i^a B_j^b$ into irreducible representations of spatial rotations and SU(2) color. We label them by the angular momentum $J$ of the operator and the dimension $R$ of its color representation. Bose symmetry permits $(J,R)=(0,1),(2,1),(1,3),(0,5)$ and $(2,5)$. Each connected two-point function $c_{JR}(t)$ carries the temporal Wilson line in the corresponding representation, with $C_R/N_c=0,1,3$ for $R=1,3,5$. We divide each correlator by its Wick contraction factor. Since $G_0$ sums three spatial and three color components, a Gaussian field in the absence of relative color rotation gives $[G_0(t)/9]^2$ in every channel. If the source rotates independently of the field, the bilinear acquires a factor $\exp[-(C_R/N_c)\Gamma_A t]$ governed by its total color representation $R$. If the field and the source rotate together, the contraction is invariant and the correlator measures only the field dynamics.

At $t=0$ the $J=0$ and $J=2$ singlets in units of the Gaussian prediction are $1.93$ and $0.70$ at $\beta_L=16$, $1.61$ and $0.78$ at $32$, $1.40$ and $0.84$ at $64$, and $1.19$ and $0.92$ at $128$. We approximate the leading non-Gaussian contribution to the logarithms of these correlators by a single function $\lambda(t)$. In this approximation the correlators $c_{01},c_{21},c_{05},c_{25}$ acquire factors $e^{4\lambda},e^{-2\lambda},e^{-2\lambda},e^\lambda$, respectively. To isolate color relaxation we form $c_{0R}^{1/3}c_{2R}^{2/3}$, which cancels this dependence for both $R=1$ and $5$. For a single magnetic insertion at each end (adjoint) and for two insertions at each end (quintet), the respective ratios are
\begin{equation*}
\begin{gathered}
D_3(t)=\frac{G(t)/9}{[c_{01}^{1/3}(t)c_{21}^{2/3}(t)]^{1/2}},\quad
D_5(t)=\frac{c_{05}^{1/3}(t)c_{25}^{2/3}(t)}{c_{01}^{1/3}(t)c_{21}^{2/3}(t)} .
\end{gathered}
\end{equation*}
Normalizing at the sampled time $t_0$ nearest $1/(4\Gamma_A^{\mathrm{LO}})$ gives the prediction $D_R(t)/D_R(t_0)=\exp[-(C_R/N_c)\Gamma_A(t-t_0)]$ in this approximation. Figure~3(a) compares the two channels at equal times, whereas Fig.~\ref{fig:pure}(b) rescales the time by $C_R/N_c$ so both predictions lie on a single exponential. Independent determinations of $\lambda(t)$ from the singlet and quintet channels in Sec.~\ref{sec:results} test how well this cancellation accounts for the connected four-point function.

\subsection{Decay rates in the adjoint and quintet channels}\label{sec:results}

\begin{figure}[t]
\includegraphics{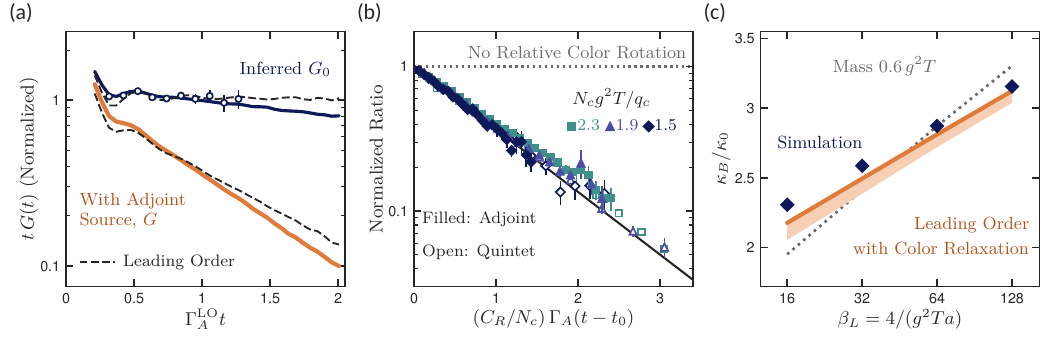}
\caption{Classical SU(2) gauge theory without the auxiliary HTL field. (a) Magnetic correlators at $N_cg^2T/q_c=1.5$ divided by the lattice $1/t$ asymptote of (4). Orange shows $G(t)$ with a local adjoint source. The circles and dark blue curve give $G_0(t)$ inferred from the singlets and the displaced source, respectively. Dashed curves include lattice dispersion at LO. (b) The ratios $D_R(t)/D_R(t_0)$ of Fig.~3(a) for a single magnetic insertion at each end (adjoint, filled) and a bilinear (quintet, open), now plotted against time rescaled by the Casimir ratio. The solid curve is $\exp[-(C_R/N_c)\Gamma_A(t-t_0)]$, with the measured $\Gamma_A$, $C_R/N_c=1$ for the adjoint and $3$ for the quintet, and $t_0$ the sample nearest $1/(4\Gamma_A^{\mathrm{LO}})$. The dotted line marks unity, the prediction for no relative color rotation. (c) $\kappa_B/\kappa_0$ compared with the overdamped approximation~\eqref{eq:strict} including hard scattering (solid line), the spread of all three predictions with color relaxation in Table~\ref{tab:purekappa} (band), and a static magnetic mass $0.6\,g^2T$ (dotted line). The error bars in (c) combine statistical and systematic uncertainties in the comparison, including a shared systematic uncertainty of $0.012$ (Sec.~\ref{sec:kappa}).}\label{fig:pure}
\end{figure}

To identify the time interval over which the ratios measure color relaxation, we first examine the finite-volume dependence of the magnetic correlator. At LO the lattice plasmons propagate without damping and return at $t\simeq L_{\mathrm{box}}$ in a periodic box of side $L_{\mathrm{box}}$. For $\beta_L=128$ this occurs at $1.1/\Gamma_A^{\mathrm{LO}}$ and raises the predicted $G_0$ in the simulation volume to $1.5$ times the $1/t$ asymptote at $\Gamma_A^{\mathrm{LO}}t=1.5$. Interactions damp the plasmons in the simulation. To suppress their return in the LO curves at $\beta_L=64$ and $128$, we use boxes of side $2L_{\mathrm{box}}$ with the lattice dispersion, gradient flow, and temporal filter of the simulation [Fig.~\ref{fig:pure}(a)].

At $\beta_L=128$ and $\Gamma_A^{\mathrm{LO}}t=0.5$, $0.75$, $1$, and $2$, the measured $G(t)$ divided by its LO value is $1.06(1)$, $1.03(1)$, $0.95(1)$, and $0.75(3)$, respectively. The corresponding ratios for $G_0(t)$ inferred from the displaced source are $1.01$, $1.04$, $0.96$, and $0.79(2)$. Both correlators agree with LO within $10\%$ through $\Gamma_A^{\mathrm{LO}}t=1$. At $\beta_L=64$ and $32$ both exceed LO by up to $30\%$ for $0.5\le\Gamma_A^{\mathrm{LO}}t\le0.75$ and fall $20\%$--$50\%$ below LO by $\Gamma_A^{\mathrm{LO}}t=2$.

At $\beta_L=128$ the upper end of the fit interval for the adjoint ratio extends past $L_{\mathrm{box}}$, as do the integrals for the low-frequency spectrum and $\kappa_B$. The quintet fit lies entirely below $L_{\mathrm{box}}$. At $\beta_L=16$ and $32$, the values of $\kappa_B$ in two volumes agree within $0.3\%$.

\begin{figure}[t]
\includegraphics{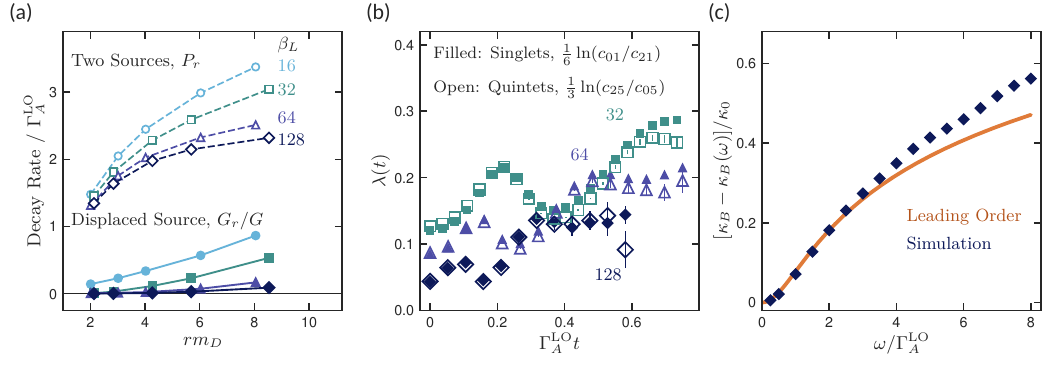}
\caption{Classical SU(2) lattice results. (a) Decay rates of $G_r/G$ (filled) and the adjoint Wilson loop $P_r$ (open) versus $rm_D$. The rates would coincide if the field rotated with the source. (b) Estimates of $\lambda(t)$ from color singlets (filled) and quintets (open). (c) Spectral difference $[\kappa_B-\kappa_B(\omega)]/\kappa_0$ at $\beta_L=128$ for unsmeared, unfiltered fields compared with the prediction from (13) with the subtraction reversed and the lattice normalization.}\label{fig:S1}
\end{figure}

\emph{Connected four-point function.} If the parametrization in Sec.~\ref{sec:method} accounts for the departure from Gaussian statistics, $\frac16\ln(c_{01}/c_{21})$ and $\frac13\ln(c_{25}/c_{05})$ give the same $\lambda(t)$. The two estimates agree within $13\%$ up to $\Gamma_A^{\mathrm{LO}}t=0.75$ at $\beta_L=32$ and $64$, although the difference exceeds the statistical errors. At $\beta_L=128$ the difference is below $6\%$ through $\Gamma_A^{\mathrm{LO}}t=0.5$ and is consistent with zero within statistical errors thereafter [Fig.~\ref{fig:S1}(b)].

The color relaxation rate inferred from the adjoint ratio depends on how the singlets are combined. In units of the rate $\Gamma_A$ measured for the static source, replacing $c_{01}^{1/3}c_{21}^{2/3}$ by $c_{21}$ or $c_{01}$ alone shifts the estimate from $0.92(1)$ to $0.74(2)$ or $1.27(3)$ at $\beta_L=32$. The same replacements shift $0.96(2)$ to $0.89(2)$ or $1.10(4)$ at $\beta_L=64$ and $0.98(9)$ to $0.82(7)$ or $1.30(21)$ at $\beta_L=128$.

\emph{Color relaxation rates.} We extract the rates in Table~\ref{tab:lattice} from the logarithmic change of each ratio between the ends of its fit interval. In units of $1/\Gamma_A^{\mathrm{LO}}$ the intervals are $[0.5,1.25]$ for the static source and the adjoint ratio and $[0.25,0.6]$ for the quintet. At $\beta_L=16,32,64$, and $128$, the adjoint ratio decays at $0.79(9)$, $0.89(4)$, $0.99(4)$, and $1.01(12)$ times the measured $\Gamma_A$, respectively. Dividing the quintet rate by $3\Gamma_A$ gives $0.81(9)$, $0.92(3)$, $0.95(2)$, and $0.95(3)$.

We also fit straight lines to the logarithms of the ratios formed from ensemble averages and to $\ln P_r$, weighting each time by the inverse jackknife variance. At $\beta_L=32,64,128$ these fits give $0.911(13)$, $0.957(23)$, and $0.981(91)$ for the adjoint and $0.869(3)$, $0.911(6)$, and $0.993(26)$ for the quintet with the same normalizations. To test sensitivity to the time interval, we fix $\Gamma_A$ from the equally weighted loop fits of Sec.~\ref{sec:method}. We fit each ratio with and without weights over $23$ intervals per channel, within $[0.3,2.0]/\Gamma_A^{\mathrm{LO}}$ for the adjoint and $[0.15,1.0]/\Gamma_A^{\mathrm{LO}}$ for the quintet. Retaining normalized rates with statistical errors below $0.15$, we find ranges of $0.80$--$0.95$, $0.82$--$1.00$, and $0.95$--$1.05$ for the adjoint and $0.78$--$1.03$, $0.87$--$1.00$, and $0.91$--$1.05$ for the quintet. At $\beta_L=16$ both the separation $r$ and the time interval have a larger effect.

At equal times the ratio of the logarithmic changes of $D_5$ and $D_3$ cancels the independently measured loop rate. Between $\Gamma_A^{\mathrm{LO}}t=0.25$ and $0.60$ we find $2.99(1)$, $3.20(1)$, $3.02(2)$, and $2.89(8)$ for $\beta_L=16,32,64,128$, respectively. We interpolate both ratios linearly at the endpoints before taking logarithms. In order of increasing $\beta_L$ the flow times $s/a^2$ are $4,8,16,16$ and the temporal filter widths in units of $a$ are $3,4,6,8$. Interpolating the logarithms instead gives $2.88(8)$ at $\beta_L=128$ and leaves the other rounded results unchanged. At $\beta_L=32$ the $7\%$ departure from the LO prediction of $3$ exceeds the statistical error, while the individual rates vary more strongly across fit intervals. Section~\ref{sec:record} gives the separate test with a projected adjoint bilinear.

In (9) the color relaxation rate $\Gamma_A$ does not depend on the wavelength of the field. When the smearing radius of the gradient flow grows from $2.8/m_D$ to $11.4/m_D$, the decay rate due to the source changes from $1.13(7)$ to $1.23(1)\,\Gamma_A^{\mathrm{LO}}$ at $\beta_L=32$, from $1.00(10)$ to $1.17(1)\,\Gamma_A^{\mathrm{LO}}$ at $\beta_L=64$, and from $1.14(8)$ (at $5.7/m_D$) to $1.16(1)\,\Gamma_A^{\mathrm{LO}}$ at $\beta_L=128$.

The displaced source provides an independent test. If the field rotated with the source, we would have $G_r/G=P_r$, so the two decay rates in Fig.~\ref{fig:S1}(a) would coincide. At $\beta_L=128$ we fit the rates over $0.5<\Gamma_A^{\mathrm{LO}}t<1.25$ at $rm_D=2.8,4.3$, and $5.7$. In units of $\Gamma_A^{\mathrm{LO}}$, the rates for $G_r/G$ are $0.004(6)$, $0.017(9)$, and $0.033(11)$, close to the LO estimates $0.009$, $0.020$, and $0.035$ from the spatial Wilson lines alone. For $rm_D=5.7$ the earlier interval $[0.25,1]/\Gamma_A^{\mathrm{LO}}$ gives $0.049(6)$, or $0.068(9)$ without filtering. The corresponding rates for $P_r$ are $1.64$, $1.98$, and $2.15$ in the interval $[0.5,1.25]/\Gamma_A^{\mathrm{LO}}$. Even at $\beta_L=16$ and $rm_D=4$, the rate $0.34\,\Gamma_A^{\mathrm{LO}}$ for $G_r/G$ is an order of magnitude below that for $P_r$.

\subsection{Systematic effects in the extraction of color relaxation rates}\label{sec:record}

The displaced-source measurement depends on the spatial parallel transport, while the local ratios depend on the connected four-point function. For $r\gg1/m_D$, the spatial Wilson lines in $G_r$ evolve as the intervening gauge field relaxes. Even for independent rotations of the source and the field, $G/G_r=1/S_r$ can therefore be large. At $\beta_L=32$ and $t=24a$, it rises from $1.13$ to $1.37$, $1.78$, and $3.05$ as $r/a$ increases from $8$ to $12$, $16$, and $24$ [Fig.~\ref{fig:hard}(c)]. A distant line in Coulomb gauge has a similar sensitivity to the relative orientation of the color frames. At $\langle U_A\rangle^2\simeq e^{-2}$ the corresponding ratios reach $5.3$--$5.4$, $3.0$--$3.4$, and $4.5$ at $\beta_L=8$, $16$, and $32$, respectively.

The combination $GP_r/G_r$ cancels $S_r$ at LO, giving $\langle U_A\rangle^2$ for independent rotations and unity if the field rotates with the local source. At $\beta_L=32$ and $t/a=12$, $18$, $24$, $30$, and $36$, the Coulomb-gauge ratio multiplied by the corresponding two-line correlator is $0.808$, $0.550$, $0.374$, $0.288$, and $0.223$. The gauge-invariant product at $r=24a$ is $0.794$, $0.542$, $0.375$, $0.298$, and $0.241$, respectively. The two determinations also agree at $\beta_L=16$ and $64$.

To separate the effect of distance from that of volume, we vary the box size at fixed time. At $\beta_L=32$ and $t=24a$, moving the reference line to the opposite half of the box gives a Coulomb-gauge ratio that grows from $1.96(10)$ to $5.9(6)$ as the side increases from $48a$ to $128a$. Its product with the two-line correlator stays between $0.37$ and $0.38$. Both observables are insensitive to volume at fixed $r$ over this range, identifying the growing separation as the origin of the effect.

At $r=16a$ and $t=24a$, the Coulomb-gauge ratio is $15\%$ below $G/G_r$. The two products differ by $6\%$ at $t=54a$. At $r=8a$ they agree within $5\%$ in boxes of side $32a$ and $48a$. In boxes of side $16a$ and $24a$, the ratio of the products at $t=24a$ is $2.5(6)$ and $0.77(5)$, respectively. At these volumes $g^2TL_{\mathrm{box}}=2$ and $3$, so the box excludes the longest magnetic wavelengths.

\emph{Connected four-point function.} Inferring $\Gamma_A$ from $G^2$ and a single singlet bilinear assumes Gaussian magnetic fluctuations. At $\beta_L=16$ and $32$, choosing the scalar or tensor singlet changes the inferred rate by more than $0.3\,\Gamma_A$, and the Wilson-loop and Coulomb-gauge calibrations differ by more than $25\%$. The difference between the singlets is present even at equal times. In the three-dimensional static theory it depends on the dimensionless smearing scale $g^2T\sqrt{s}$. At $g^2T\sqrt{s}=0.25$, for example, the scalar singlet divided by its Gaussian value is $1.305$, $1.297$, $1.298$, and $1.296$ at $\beta_L=16$, $32$, $64$, and $128$. At small smearing radii, $\lambda(0)\simeq0.20\,g^2T\sqrt{s}$ accounts for the leading deviations in both singlets [Fig.~\ref{fig:hard}(b)].

To test the same effect in the quintet, we compare $c_{J5}/c_{J1}$ directly with a quintet Wilson loop at the smallest available separation with $rm_D\ge3.9$. At $\beta_L=8$ the loop already shows confinement at $r=4/m_D$, so we use $\beta_L\ge16$. We fit the logarithm of each ratio against half the logarithm of the absolute loop expectation value. Beginning at $t\ge3/m_D$, we include consecutive samples only while the ratio exceeds $e^{-3}$ of its initial value, weighting each point by the square of the ratio.

At the flow times of Table~\ref{tab:lattice} and $\beta_L=16$--$64$, the slopes for $J=0$ and $2$ range from $0.83$ to $1.27$. Reducing the flow time by a factor of four at $\beta_L=64$ raises the scalar result to $1.44(1)$. At $\beta_L=128$ the scalar and tensor give $1.57(7)$ and $0.95(2)$, respectively. Fitting the combined ratio $D_5$ that cancels $\lambda(t)$ gives a slope of $1.12(3)$ against the same loop.

\emph{Mixing of the adjoint bilinear with the magnetic field.} The $(J,R)=(1,3)$ bilinear $\mathcal B_i^a=\tfrac12\epsilon_{ijk}\epsilon^{abc}B_j^bB_k^c$ has the quantum numbers of $B_i^a$. To remove the single-field contribution we use the symmetrized mixed correlator $M(t)$. In temporal gauge, with repeated indices summed,
\begin{equation*}
\begin{gathered}
M(t)=\tfrac12\big\langle\mathcal B_i^a(t)B_i^a(0)+B_i^a(t)\mathcal B_i^a(0)\big\rangle,\quad
c_{13}(t)=\frac{\langle\mathcal B_i^a(t)\mathcal B_i^a(0)\rangle}{18},\quad
c_{13}^{\mathrm{proj}}(t)=c_{13}(t)-\frac{M(t)^2}{18G(t)} .
\end{gathered}
\end{equation*}
The factor $18$ counts two Wick contractions for each of the nine components, whereas $G(t)$ sums the nine single-field correlators without a prefactor. Subtracting the single-field contribution removes $67\%$--$80\%$ of $c_{13}$ in the fit interval and gives rates in units of $\Gamma_A$ of $0.93$--$0.99$, $0.94$--$1.02$, $1.09$--$1.17$, and $0.95(25)$ at $\beta_L=16$, $32$, $64$, and $128$, respectively.

To compare two bilinears, we replace $D_3$ by $c_{13}^{\mathrm{proj}}$ divided by $c_{01}^{1/3}c_{21}^{2/3}$. For $0.25\le\Gamma_A^{\mathrm{LO}}t\le0.60$, the ratio of the logarithmic changes of $D_5$ and this projected ratio is $3.00(3)$, $2.46(2)$, $3.24(6)$, and $3.05(24)$ in order of increasing $\beta_L$. At $\beta_L=32$ the $18\%$ deficit relative to $3$ is much larger than the statistical error. Plasma oscillations are still visible at the lower endpoint $t\simeq4.8/m_D$. Extending the interval down to $t=0$ gives $2.80(3)$ at this coupling, while the single-field adjoint operator gives $3.00(1)$, $3.10(1)$, $2.99(1)$, and $2.93(5)$ at the four couplings. The interval dependence is thus stronger for the projected bilinear.

\subsection{Time integrals and the magnetic spectrum}\label{sec:aak}

To quantify how much the loss of color coherence reduces $\kappa_B(t)$, we integrate the difference between the correlators with and without color relaxation. At LO the hard contribution cancels in
\begin{equation}\label{eq:D}
\begin{gathered}
\Delta\kappa_B(t)=\frac{g^2}{3N_c}\int_0^t\!dt'\,[G_0(t')-G(t')] .
\end{gathered}
\end{equation}
Identical color rotations of source and field give zero, whereas integrating the lattice $1/t$ tail gives $0.226\,[\ln(\Gamma_A^{\mathrm{LO}}t)+\gamma_E+E_1(\Gamma_A^{\mathrm{LO}}t)]$ in units of $\kappa_0$, with $E_1$ defined in~\eqref{eq:kt}.

For the smeared and filtered ensembles in Fig.~\ref{fig:pure}(a), we evaluate~\eqref{eq:D} at $\beta_L=32,64$, and $128$. At $\Gamma_A^{\mathrm{LO}}t=2$ the displaced source with $rm_D\simeq6$ gives $\Delta\kappa_B/\kappa_0=0.239(1)$, $0.260(1)$, and $0.275(2)$, while the singlet combination gives $0.188(3)$, $0.233(6)$, and $0.27(8)$. At $\Gamma_A^{\mathrm{LO}}t=1.5$ the two determinations give $0.201(1)$, $0.215(1)$, $0.229(1)$ and $0.158(2)$, $0.193(3)$, $0.223(14)$, respectively.

At $\beta_L=128$ and $t=2/\Gamma_A^{\mathrm{LO}}>L_{\mathrm{box}}$, varying $rm_D$ from $4.3$ to $8.5$ shifts $\Delta\kappa_B/\kappa_0$ from $0.248$ to $0.294$. The continuum $1/t$ approximation gives $0.298$ at this time. With the simulation volumes and smearing at the three couplings, the overdamped lattice modes give $0.225$, $0.235$, and $0.259$, compared with $0.252$, $0.273$, and $0.311$ from full lattice HTL evolution.

The long-time tail entering~\eqref{eq:kt} also determines the low-frequency spectrum. For the unsmeared field a $1/t$ tail extending to infinite time would make $\kappa_B-\kappa_B(\omega)$ divergent. At $\beta_L=128$ a magnetic screening scale of order $g^2T$ and color relaxation at the rate $\Gamma_A$ would affect similar frequencies. At $\omega/\Gamma_A^{\mathrm{LO}}=1,2,4$, and $6$, the simulation yields $0.071(10)$, $0.181(7)$, $0.349(6)$, and $0.460(7)$ in units of $\kappa_0$, compared with $0.078$, $0.182$, $0.320$, and $0.407$ from (13) in the lattice normalization [Fig.~\ref{fig:S1}(c)].

\emph{Integrated correlation times.} Earlier simulations in temporal gauge~\cite{AAK01} measured the correlators of the smeared magnetic field and of $\mathbf D\times\mathbf B$, both of which carry an adjoint Wilson line, and the connected singlet correlator of $B_i^aB_i^a$. The integrated correlation time $t_{\mathrm{int}}$ is the integral over $t>0$ of the correlator normalized at $t=0$. At $\beta_L=8.33$--$15$ in boxes of side $2.4\,\beta_La$, all three times were of order $1/(g^2T)$ and depended only weakly on $a$. Color conductivity predicts a stronger dependence, $t_{\mathrm{int}}\propto1/(g^4T^2a)$.

We repeated the measurements for $\mathbf B$ and its bilinears with the same spatial gradient-flow time, $s=3.84/(g^2T)^2$, and box geometry, extending the range to $\beta_L=128$. For $B_i^aB_i^a$ we subtract the squared ensemble mean. We integrate each correlator until it falls to $2\%$ of its initial value or the trajectory ends. Table~\ref{tab:aak} gives the inverse times $4/(g^2Tt_{\mathrm{int}})$. For $\beta_L\le15$, the results for $G(t)$ and $B_i^aB_i^a$ agree within $6\%$ with the earlier simulations~\cite{AAK01}.

\begin{table}[ht]
\caption{Inverse integrated correlation times $4/(g^2T\,t_{\mathrm{int}})=\beta_La/t_{\mathrm{int}}$ at the smearing radius and volume used in~\cite{AAK01}, with LO predictions for $G(t)$ and a color-singlet bilinear. The final column tests the scaling $t_{\mathrm{int}}\propto1/(g^4T^2a)$ predicted by the color conductivity for the $J=2$ singlet. Uncertainties are statistical.}\label{tab:aak}
\begin{ruledtabular}
\begin{tabular}{ccccccccc}
$\beta_L$ & sites & $G$ & $B_i^aB_i^a$ & singlet, $J=2$ & quintet & leading order, $G$ & leading order, singlet & $\beta_L^2a/t_{\mathrm{int}}$, $J=2$\\
\hline
$8.33$ & $20^3$ & $1.945(1)$ & $2.206(5)$ & $2.582(3)$ & $3.574(2)$ & $2.02$ & $0.28$ & $21.5$\\
$10$ & $24^3$ & $1.886(2)$ & $2.10(1)$ & $2.462(4)$ & $3.570(2)$ & $1.81$ & $0.37$ & $24.6$\\
$12.5$ & $30^3$ & $1.808(2)$ & $1.91(2)$ & $2.281(4)$ & $3.581(3)$ & $1.58$ & $0.51$ & $28.5$\\
$15$ & $36^3$ & $1.737(2)$ & $1.77(2)$ & $2.143(6)$ & $3.586(3)$ & $1.43$ & $0.59$ & $32.1$\\
$32$ & $76^3$ & $1.384(3)$ & $1.07(3)$ & $1.314(9)$ & $3.524(5)$ & $0.99$ & $0.43$ & $42.1(3)$\\
$64$ & $152^3$ & $1.072(5)$ & $0.56(2)$ & $0.66(1)$ & $3.166(6)$ & $0.78$ & $0.27$ & $42.3(7)$\\
$128$ & $304^3$ & $0.870(7)$ & $0.23(1)$ & $0.33(1)$ & $2.69(2)$ & $0.67$ & $0.14$ & $42(1)$\\
\end{tabular}
\end{ruledtabular}
\end{table}

Since the smeared magnetic correlator $G_0(t)$ decays as $1/t$ at LO, a color-singlet bilinear has a $1/t^2$ tail and $t_{\mathrm{int}}\propto s^{3/2}m_D^2\propto1/(g^4T^2a)$. The factor $e^{-\Gamma_At}$ in $G(t)$ limits its correlation time to order $1/\Gamma_A$ up to a logarithm. For $\beta_L=32$--$128$ the $J=2$ singlet, which has zero mean, follows the color-conductivity scaling $t_{\mathrm{int}}=0.38/(g^4T^2a)$ within $3\%$.

At $\beta_L=128$ the normalized correlators of $B_i^aB_i^a$ and the $J=2$ singlet are still $0.17(3)$ and $0.04(1)$ at the trajectory end. Their reported times therefore include only the measured part of the tail. Relative to the correlation time of $G(t)$, the $J=2$ singlet time rises from $0.75$--$0.81$ at $\beta_L\le15$ to $2.7$ at $\beta_L=128$. The corresponding scalar ratio rises from $0.88$--$0.98$ to $3.9$. Subtracting the spatial mean on each time slice instead gives $4/(g^2Tt_{\mathrm{int}})=2.31$, $2.20$, $2.02$, $1.88$, $1.13(2)$, $0.58(1)$, and $0.28(2)$ for $B_i^aB_i^a$ in the order of Table~\ref{tab:aak}. With this subtraction the ratio at $\beta_L=128$ is $3.1$.

The similar correlation times at $\beta_L\le15$ reflect comparable rates of color relaxation and nonlinear magnetic damping. For $0.4\le t/(\beta_La)\le1.0$ and $\beta_L=8.33,15,32$, and $128$, the inferred magnetic correlator $G_0(t)$ decays at rates $1.93(1),1.36(1),0.59$, and $0.11$ in units of $1/(\beta_La)$. In the same units the color relaxation rate inferred from the adjoint ratio varies much less, taking values $0.93(1),0.92(1),0.72,0.69$, close to one third of the quintet rate, $1.00(1),0.96,0.73,0.69$. The correlation time of $G$ thus rises from $1/(3\Gamma_A^{\mathrm{LO}})$ at $\beta_L\le15$ to $0.64/\Gamma_A^{\mathrm{LO}}$ at $\beta_L=128$.

Although the $J=2$ singlet follows the predicted scaling, its LO correlation time exceeds the measured value by factors of $3.0,2.5$, and $2.3$ at $\beta_L=32,64$, and $128$. The flow time $s=3.84/(g^2T)^2$ selects momenta $0.5\,g^2T$--$1\,g^2T$, where magnetic self-interactions remain of order unity at every lattice spacing.

\subsection{Matching and the static chromomagnetic coefficient}\label{sec:kappa}

Hard lattice gauge modes with $k\sim1/a$ supply most of $\kappa_B$ in Table~\ref{tab:lattice}. In this region two free modes of equal frequency couple through the lattice three-gluon vertex and the quadratic terms in the clover field. After subtracting the HTL contribution, the hard lattice gauge modes give a constant $0.547(7)$ in units of $\kappa_0$, independent of $\beta_L$. The anisotropy of lattice Landau damping gives a further shift $-0.010$. For $\kappa_E$ the same calculation gives $3.177(6)$, in agreement with the published value $3.176$~\cite{LMPT09}.

For a box of side $L_{\mathrm{box}}$ we use lattice momenta $k_i=(2/a)\sin(\pi n_i a/L_{\mathrm{box}})$, with integer mode numbers $n_i$ in the first Brillouin zone. The clover weight is $w(\mathbf k)=\sum_{i<j}(k_i^2+k_j^2)(1-a^2k_i^2/4)(1-a^2k_j^2/4)$. Since the linear curl vanishes for the zero mode, adding the soft sum
\begin{equation}\label{eq:strict}
\begin{gathered}
\frac{g^2C_F}{3L_{\mathrm{box}}^3}\sum_{\mathbf k\ne0}\frac{w(\mathbf k)}{2k^2}\,\frac{4T}{\gamma_k+\Gamma_A^{\mathrm{LO}}},\quad\gamma_k=1.48\,\frac{4k^3}{\pi m_D^2},
\end{gathered}
\end{equation}
to the hard and anisotropy terms gives the lattice counterpart of the static limit of (11). For $ak\ll1$ the weight approaches $2k^2$. We estimate corrections to the overdamped approximation in two ways, by evolving the full lattice HTL equations in real time including plasma oscillations, and by integrating the lattice HTL Landau cut in frequency space. Both calculations retain the factor $e^{-\Gamma_A^{\mathrm{LO}}t}$ from the Wilson line.

\begin{table}[ht]
\caption{Pure gauge results for $\kappa_B/\kappa_0$ extrapolated to zero time step. Parentheses give the statistical errors of the simulations at step $0.1a$. The first three predictions use the overdamped approximation~\eqref{eq:strict}, real-time lattice HTL evolution, and integration over the Landau cut, respectively. The last three replace color relaxation by a static magnetic mass $c\,g^2T$.}\label{tab:purekappa}
\begin{ruledtabular}
\begin{tabular}{ccccccccc}
$\beta_L$ & $N_cg^2T/q_c$ & simulation & overdamped & real-time HTL & Landau cut & $c=0.4$ & $c=0.6$ & $c=0.8$\\
\hline
$16$ & $2.9$ & $2.3070(13)$ & $2.176$ & $2.104$ & $2.055$ & $2.219$ & $1.951$ & $1.762$\\
$32$ & $2.3$ & $2.5864(14)$ & $2.494$ & $2.425$ & $2.386$ & $2.671$ & $2.412$ & $2.221$\\
$64$ & $1.9$ & $2.8720(25)$ & $2.811$ & $2.744$ & $2.720$ & $3.110$ & $2.872$ & $2.685$\\
$128$ & $1.5$ & $3.1551(65)$ & $3.123$ & $3.070$ & $3.039$ & $3.485$ & $3.304$ & $3.139$\\
\end{tabular}
\end{ruledtabular}
\end{table}

For $\beta_L=16$, $32$, $64$, and $128$ we integrate to $100a$, $200a$, $400a$, and $800a$, respectively. At step $0.1a$ we obtain $2.3514(13)$, $2.6345(14)$, $2.9237(25)$, and $3.2105(65)$. Table~\ref{tab:purekappa} includes the time-step correction $-0.0444-0.0053\ln(\beta_L/16)$. The constant follows from fitting a polynomial in the time step with quadratic and quartic terms at $\beta_L=16$, with calibration values $2.3194(16)$, $2.3530(10)$, and $2.505(4)$ at steps $0.05a$, $0.1a$, and $0.2a$. The logarithmic term comes from the LO leapfrog evolution. At $\beta_L=64$ the predicted shift of $-0.052$ agrees with the estimate $-0.048(4)$ from halving the step.

For the real-time HTL prediction we average the integrals up to the simulation endpoint and up to $4/\Gamma_A^{\mathrm{LO}}$. Their difference estimates the sensitivity to plasma oscillations in the finite box. The comparison in Fig.~\ref{fig:pure}(c) combines this difference in quadrature with the statistical error, a time-step uncertainty of $0.003\ln(\beta_L/16)$, and a shared uncertainty of $0.012$. The shared terms are $0.007$ from the calibration and hard scattering combined and about $0.01$ from the small number of directions available to the lowest momentum modes.

At $\beta_L=16$, $32$, $64$, and $128$ the simulations exceed the overdamped prediction by $6.0\%$, $3.7\%$, $2.2\%$, and $1.0\%$, respectively (Table~\ref{tab:purekappa}). The corresponding excesses are $9.7\%$, $6.7\%$, $4.7\%$, and $2.8\%$ for real-time HTL evolution and $12\%$, $8\%$, $6\%$, and $4\%$ for the Landau cut. Dividing the excess in $\kappa_B/\kappa_0$ by $N_cg^2T/q_c$ gives a ratio that falls from $0.070$ to $0.057$ for real-time evolution and from $0.087$ to $0.078$ for the Landau cut. In the overdamped approximation it falls by a factor of two, from $0.045$ to $0.022$.

The slope of $\kappa_B/\kappa_0$ with respect to $\ln\beta_L$ eliminates the additive constant from hard lattice gauge modes and probes the infrared cutoff. Between $\beta_L=16$ and $128$ the measured slope is $0.41$. The three predictions with color relaxation give $0.46$, $0.46$, and $0.47$ in the order of Table~\ref{tab:purekappa}. A static mass $c\,g^2T$ gives steeper slopes of $0.61$, $0.65$, and $0.66$ for $c=0.4$, $0.6$, and $0.8$, respectively. For $c=0.6$ the prediction agrees with the simulation within statistical errors at $\beta_L=64$, yet the simulation lies $18\%$ above it at $16$ and $4.5\%$ below it at $128$. The residual also changes sign for $c=0.4$. For $c=0.8$ the excess falls from $31\%$ at $\beta_L=16$ to $7\%$ at $64$ and $0.5\%$ at $128$.

A fit at all four couplings with a free mass coefficient $c$ and a correction of order $N_cg^2T/q_c$ requires $c\gtrsim1.5$ and a correction of at least $40\%$ at $\beta_L=16$. This mass is comparable to the lightest three-dimensional SU(2) glueball mass $\simeq1.3\,g^2T$, about four times the square root of the string tension~\cite{Teper98}. The calculations with color relaxation agree within $6\%$--$12\%$ without a fit. In the final quarter of the integration interval, $\kappa_B(t)/\kappa_0$ increases by $0.0005(6)$ at $\beta_L=32$ and $0.0014(15)$ at $\beta_L=64$, compared with $0.065$ for a persistent $1/t$ tail.

In pure gauge theory the lattice spacing fixes $m_D$, so varying $a$ changes both the magnetic dynamics and the separation of scales. Even at $\beta_L=128$ we have $N_cg^2T/q_c=1.5$. With a smearing radius $11/m_D$, the decay rates of $G_0(t)$ at $\beta_L=16$, $32$, $64$, and $128$ are $0.88$, $0.75$, $0.65$, and $0.59$ times the color relaxation rate of a static source. At $\beta_L=128$ the cutoff inferred from the flow-time dependence of $\kappa_B$ varies between $0.4\,q_c$ and $0.6\,q_c$ with the fit interval. The auxiliary field in Sec.~\ref{sec:htlmethod} lets us vary $m_D$ independently at fixed $g^2T$ and reach values of $N_cg^2T/q_c$ almost eight times smaller.

\section{Classical SU(2) gauge theory with an auxiliary HTL field}\label{sec:htl}

\subsection{Discretization and numerical checks}\label{sec:htlmethod}

In the pure gauge theory $a^2m_D^2=4.04/\beta_L$, so $N_cg^2T/q_c$ decreases only as $\beta_L^{-1/3}$. We adapt the lattice HTL formulation developed for the sphaleron rate~\cite{BMR00}, in which the auxiliary field $W$ in~\eqref{eq:vlasov} describes fluctuations of the hard-parton distribution. The Debye mass associated with $W$ is an independent parameter. At fixed $a$, $N_cg^2T/q_c\propto(\beta_Lm_D)^{-2/3}$, allowing us to reach $0.19$ on a lattice of $56^3$ sites.

We discretize the velocity dependence of $W$ with a $50$-point Lebedev quadrature, exact for polynomials in $\mathbf v$ through degree $11$. In our staggered discretization the central covariant difference couples sites of opposite spatial parity. We keep the part of $W$ that is even in $\mathbf v$, which contains the charge density, on the even sites and the odd part, which contains the current, on the odd sites. The complementary variables decouple. With time step $\delta t$, we work in temporal gauge and evaluate the links and the odd part of $W$ at $t$ and the electric field and the even part of $W$ at $t+\frac12\delta t$. This leapfrog scheme conserves Gauss's law exactly and the energy up to $O(\delta t^2)$.

At $\omega\ll q$ Landau damping transfers power to successively higher angular multipoles of $W$. A finite quadrature truncates this transfer. To reproduce the low-frequency response, we damp the multipoles with $l\ge2$ at rates $\nu_l$ and add thermal noise that preserves the equilibrium distribution. The damping step is local and gauge covariant, and conserves charge ($l=0$) and current ($l=1$). We fix the rates in the free theory by matching the static transverse conductivity to $\pi m_D^2/(4q)$. The resulting values of $a\nu_l$ are $0.0205$, $0.0862$, $0.265$, and $0.889$ for $l=2,\dots,5$, and $10$ for the remaining linear combinations of directions. For $0.06<aq<1.5$ the root-mean-square deviation is $4\%$ and the maximum is $7\%$. We include this momentum dependence in the LO lattice prediction. The angular resolution of about $0.3$ radians cuts off the collinear logarithms of Sec.~\ref{sec:corr}.

The equal-time distribution of $\mathbf B$ is that of the three-dimensional magnetostatic theory with coupling $g^2T$, up to a relative shift $g^2N_cT/(48\pi m_D)<3\times10^{-3}$ in the coupling. Thus varying $m_D$ leaves this distribution unchanged to the stated accuracy while changing the magnetic relaxation time in proportion to $m_D^2$.

We initialize the links with a heat bath, project the Gaussian electric fields and $W$ onto Gauss's law, and evolve the system in real time before measuring the correlators. The time step is $0.3a$, with damping of $W$ every third step and $20$ sweeps of heat bath and overrelaxation between trajectories. We measure the smeared correlators at spatial gradient-flow times $s=a^2$ and $2a^2$ and construct the spatial lines in $G_r$ and $P_r$ from the links at $s=a^2$. To obtain $\kappa_B(t)$ we sample the unsmeared clover correlator every $0.9a$ and apply the trapezoidal rule to both the simulation and the LO prediction. In three tests at $a^2m_D^2=2$, Simpson's rule changes each by up to $0.034$ in units of $\kappa_0$ and their difference by less than $0.002$.

We label ensembles by $(\beta_L,a^2m_D^2)$. For the tests below we compare with the linearized lattice evolution on the sampled sites, supplemented by the contribution of hard gauge modes as described in Sec.~\ref{sec:htllo}.

Without damping, the energy is conserved to $4\times10^{-5}$ at $\delta t=0.2a$, with deviations proportional to $\delta t^2$, and Gauss's law holds to $10^{-5}$. Time reversal and gauge covariance hold to single precision ($10^{-6}$). The electric field and $W$ carry $40.50(5)\,T$ per site, compared with $40.5\,T$ from equipartition. At $\beta_L=4000$, where the gauge dynamics is effectively linear, the measured correlators agree with LO within $1\%$--$2\%$.

We ran the same simulation on central and graphics processing units with independent random streams. All $13$ observables tested at $(32,2)$ agree within $1.6$ standard deviations, with comparable agreement at $(64,2)$.

At $(32,2)$, halving the time step and increasing the box side from $32a$ to $48a$ change the excess of $\kappa_B/\kappa_0$ over LO by $-0.015(8)$ and $-0.005(4)$, respectively. The smallest $L_{\mathrm{box}}q_c$ occurs at $(256,2)$. There the excess is $0.035(13)$ for the original parameters, $0.052(8)$ in a box of side $72a$ instead of $56a$ ($30$ trajectories), and $0.025(17)$ at half the time step ($20$ trajectories). Dividing by $N_cg^2T/q_c$ gives $0.18(7)$, $0.27(4)$, and $0.13(9)$, with a mean of $0.23(3)$. Relative to the mean of $0.16$ over all ensembles, this corresponds to a shift of $0.014$ in $\kappa_B/\kappa_0$.

Starting from a cold lattice, the magnetic energy smeared to $s=4a^2$ reaches equilibrium within the first $30$ of $150$ heat-bath sweeps. To check for residual effects in $\kappa_B$ we compare the first trajectory of each independent stream with the subsequent trajectories. In seven of the eight ensembles with multiple streams the differences are below $1.7$ standard deviations. At $(32,0.5)$, with only two streams, the first trajectories give a value higher by $0.15(4)$. Omitting them reduces the excess over LO from $0.22$ to $0.21$. The first and second halves of the streams agree within $1.5$ standard deviations in every ensemble.

\subsection{Color relaxation at different source positions}\label{sec:htllo}

Figure~3(b) compares a source displaced from the magnetic insertions with a local source, and then compares local sources on the two sublattices. Both measurements use the same gauge configurations for the two sources in each pair. In a periodic box the linearized evolution couples 62 variables for each pair of wave vectors $\mathbf k$ and $\mathbf k+(\pi,\pi,\pi)/a$. We iterate the linear equations with the same time step and damping as in the simulation. This gives the clover correlator $G_0(t)$ and the second-cumulant approximation $\chi(t)$ to $-\ln\langle U_A(t)\rangle$ for each sublattice. For SU(2), the contribution to $\kappa_B(t)$ from the linear theory is $(g^2/6)\int_0^t dt'\,G_0(t')e^{-\chi(t')}$, averaged over the sites sampled.

Hard lattice gauge modes add $4.04/(\beta_L a^2)$ to the squared Debye mass. Dividing this contribution by the squared Debye mass $m_D^2$ due to $W$ defines the ratio $f_{\mathrm{w}}=4.04/(\beta_L a^2m_D^2)$, which ranges from $0.008$ to $0.25$. This ratio multiplies the hard contribution $0.547$ in Sec.~\ref{sec:kappa}. We include the additional Landau damping mode by mode and estimate the corresponding color relaxation rate from pure gauge theory. The LO lattice prediction combines the linear calculation with this estimate, without fitting parameters to the simulations. We denote the resulting time integral by $\kappa_B^{\mathrm{LO}}(t)$ and its asymptotic value by $\kappa_B^{\mathrm{LO}}$. Table~\ref{tab:waves} lists the two terms separately.

The hard lattice gauge modes account for $0.6\%$--$16\%$ of the sum, comparable in some ensembles to the measured excess over LO. Section~\ref{sec:htlres} tests this estimate by varying $f_{\mathrm{w}}$. Replacing the thermal initial state by the stationary distribution of the discrete evolution changes $\kappa_B/\kappa_0$ by less than $0.003$ and $\chi$ by $0.9\%$.

A source on an even site experiences stronger electric fluctuations because the hard color charge resides on that sublattice. In units of $g^2N_cT/(8\pi)$ the LO rates $\Gamma_{\mathrm{even}}$ and $\Gamma_{\mathrm{odd}}$ are $2.2$ and $0.66$ for $a^2m_D^2=2$, $1.8$ and $0.90$ for $0.5$, $2.1$ and $0.81$ for $1$, and $1.9$ and $0.48$ for $4$. We evaluate the LO correlators on the sites sampled in each ensemble. Spatial gradient flow suppresses the sublattice dependence of the magnetic field, allowing us to compare sources with different color relaxation rates in nearly the same slow field.

For $q_c$ in Fig.~3(b)--(d) and Tables~\ref{tab:htl} and~\ref{tab:waves}, we use (2) with the rate for the sampled sites and the replacement $m_D^2\to m_D^2(1+0.67694 f_{\mathrm{w}})$ for Landau damping by hard lattice gauge modes. The ensembles $(32,0.5)$ and $(128,2)$ sample both sublattices with equal weight. The other eight sample even sites for the unsmeared integral, including the three shown as functions of $\Gamma_{\mathrm{even}}t$ in Fig.~3(c).

To compare the integrals across ensembles independently of the choice of source, we select the nearest sampled times using a site-averaged reference rate $\Gamma_{\mathrm{ref}}$ (Table~\ref{tab:htl}). At $(128,0.125)$ and $(128,0.5)$ we use $(\Gamma_{\mathrm{even}}+\Gamma_{\mathrm{odd}})/2$. For the other ensembles, we extract the rate from the site-averaged linear correlator. These prescriptions differ by at most $1.2\%$ where both are available. While this reference rate sets the times, the rate for the sampled sources determines both the LO correlator and $q_c$.

\begin{table*}[ht]
\caption{Classical SU(2) simulations with the auxiliary HTL field $W$. For each box of side $L_{\mathrm{box}}$ we give the trajectory count $N_{\mathrm{tr}}$ and the reference rate used to select the sampling times. The three middle columns compare the exponent $\chi_r=-\ln(GP_r/G_r)$ at $r=8a$ with LO. The final columns give the increase in $\kappa_B(t)/\kappa_0$ between the samples nearest $\Gamma_{\mathrm{ref}}t=1.25$ and $2.5$. At $(128,0.125)$ the trajectory ends at $\Gamma_{\mathrm{ref}}t=2.449$. The last column omits color relaxation. Errors are jackknife estimates over trajectories.}\label{tab:htl}
\begin{ruledtabular}
\begin{tabular}{cccccccccccccc}
& & & & & & & & \multicolumn{3}{c}{$\chi_r/\chi_r^{\mathrm{LO}}$ at $\Gamma_{\mathrm{ref}}t=$} & \multicolumn{3}{c}{increase in $\kappa_B(t)/\kappa_0$}\\
$\beta_L$ & $a^2m_D^2$ & sites & $N_{\mathrm{tr}}$ & $a\Gamma_{\mathrm{ref}}$ & $\frac{N_cg^2T}{q_c}$ & $g^2TL_{\mathrm{box}}$ & $\frac{2\pi}{L_{\mathrm{box}}q_c}$ & $0.5$ & $1$ & $1.5$ & simulation & LO & $\Gamma_A=0$\\
\hline
$32$ & $0.5$ & $48^3$ & $32$ & $0.014328$ & $1.33$ & $6.0$ & $0.70$ & $1.078(4)$ & $1.094(8)$ & $1.077(15)$ & $0.046(7)$ & $0.038$ & $0.206$\\
$128$ & $0.125$ & $112^3$ & $30$ & $0.003182$ & $0.85$ & $3.5$ & $0.76$ & $1.11(2)$ & $1.11(3)$ & $1.10(6)$ & $0.038(15)$ & $0.008$ & $0.118$\\
$64$ & $0.5$ & $64^3$ & $269$ & $0.006953$ & $0.80$ & $4.0$ & $0.63$ & $1.072(2)$ & $1.074(4)$ & $1.067(10)$ & $0.026(3)$ & $0.018$ & $0.190$\\
$32$ & $2$ & $32^3$ & $360$ & $0.014233$ & $0.76$ & $4.0$ & $0.60$ & $1.034(1)$ & $1.034(1)$ & $1.033(2)$ & $0.019(1)$ & $0.016$ & $0.214$\\
$64$ & $1$ & $56^3$ & $78$ & $0.007229$ & $0.61$ & $3.5$ & $0.55$ & $1.039(2)$ & $1.028(4)$ & $1.041(10)$ & $0.018(4)$ & $0.017$ & $0.219$\\
$128$ & $0.5$ & $80^3$ & $40$ & $0.003449$ & $0.51$ & $2.5$ & $0.64$ & $1.043(4)$ & $1.029(12)$ & $1.08(3)$ & $0.017(7)$ & $0.018$ & $0.150$\\
$64$ & $2$ & $40^3$ & $85$ & $0.007069$ & $0.48$ & $2.5$ & $0.61$ & $1.022(1)$ & $1.021(2)$ & $1.015(5)$ & $0.015(2)$ & $0.014$ & $0.189$\\
$64$ & $4$ & $40^3$ & $89$ & $0.006051$ & $0.40$ & $2.5$ & $0.50$ & $1.023(1)$ & $1.024(2)$ & $1.023(3)$ & $0.013(1)$ & $0.015$ & $0.221$\\
$128$ & $2$ & $48^3$ & $83$ & $0.003536$ & $0.35$ & $1.5$ & $0.73$ & $1.023(2)$ & $1.023(3)$ & $1.028(5)$ & $0.056(3)$ & $0.051$ & $0.194$\\
$256$ & $2$ & $56^3$ & $36$ & $0.001776$ & $0.19$ & $0.9$ & $0.69$ & $1.016(5)$ & $0.994(12)$ & $0.98(2)$ & $0.014(9)$ & $0.014$ & $0.169$\\
\end{tabular}
\end{ruledtabular}
\end{table*}

\begin{figure}[t]
\includegraphics{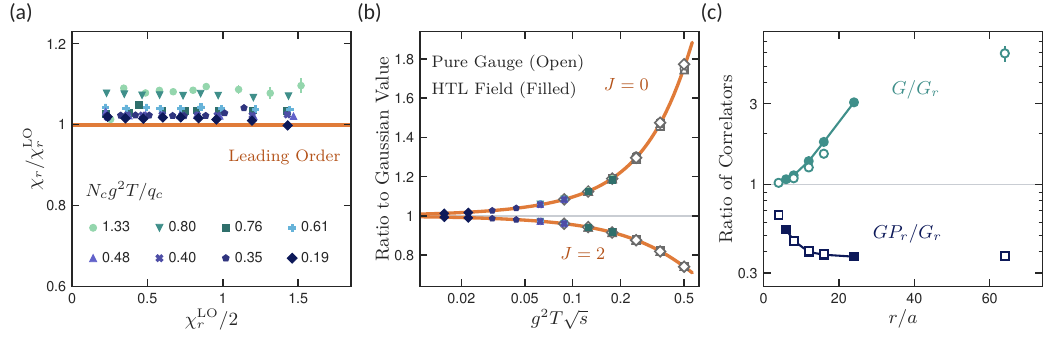}
\caption{(a) Displaced-source exponent relative to LO at $r=8a$. The horizontal line marks equality. The symbols identify $N_cg^2T/q_c$ for the eight ensembles in (a) and (b). Both panels use the full samples in Table~\ref{tab:htl}, including all $269$ trajectories at $(64,0.5)$. (b) Equal-time singlet correlators divided by their Gaussian values in pure gauge theory (open, $\beta_L=16$--$128$) and with $W$ (filled). Curves are fits to the pure gauge results. (c) Local and displaced correlators in pure gauge theory at $\beta_L=32$ and $t=24a$, with spatial Wilson lines (filled) or in Coulomb gauge (open). The rightmost open symbols represent a line in the opposite half of a $128^3$ box.}\label{fig:hard}
\end{figure}

We first check how closely the ensembles reproduce the magnetic fluctuations at equal time. Figure~\ref{fig:hard}(b) shows the singlet ratios $c_{J1}(0)/[G(0)/9]^2$. Fitting the pure gauge results as functions of $g^2T\sqrt s$ gives
\begin{equation*}
\begin{gathered}
\ln\frac{c_{01}(0)}{[G(0)/9]^2}=0.815\,g^2T\sqrt s+1.172\,g^4T^2s-1.098\,g^6T^3s^{3/2},\\
\ln\frac{c_{21}(0)}{[G(0)/9]^2}=-0.411\,g^2T\sqrt s-0.545\,g^4T^2s+0.342\,g^6T^3s^{3/2}.
\end{gathered}
\end{equation*}
At $g^2T\sqrt s=0.125$, the ensembles with $a^2m_D^2=0.5$ and $2$ give $1.128(2)$ and $1.125(1)$ for $J=0$, compared with $1.125$ from the pure gauge fit. Across all eight ensembles the largest absolute deviations from the fits are $0.0076$ for $J=0$ and $0.0022$ for $J=2$, exceeding the statistical errors. For $N_cg^2T/q_c\le0.5$ the departures from Gaussian statistics are below $9\%$.

\emph{Displaced source.} At separation $r$ we measure $\chi_r(t)=-\ln[ G(t)P_r(t)/G_r(t)]$. The LO prediction $\chi_r^{\mathrm{LO}}(t)$ approaches $2\chi(t)$ for $r\gg1/m_D$. Table~\ref{tab:htl} and Fig.~\ref{fig:hard}(a) compare the measured and predicted exponents at finite $r$. For the eight ensembles in the figure, over $4\le r/a\le12$ and $0.25\le\Gamma_{\mathrm{ref}}t\le1.5$, the ratio $\chi_r/\chi_r^{\mathrm{LO}}$ ranges from $0.98$ to $1.04$ at $a^2m_D^2\ge1$ and from $0.96$ to $1.12$ at $(32,0.5)$ and $(64,0.5)$. In the latter two ensembles, hard lattice gauge modes supply $20\%$ and $11\%$ of the total squared Debye mass, respectively. These fractions are $f_{\mathrm{w}}/(1+f_{\mathrm{w}})$.

The residual dependence on $f_{\mathrm{w}}$ tests the estimate of the contribution of hard lattice gauge modes to the rate. At $r=8a$ and $\Gamma_{\mathrm{ref}}t\simeq1$, the ratios at $(32,2)$, $(64,0.5)$, and $(32,0.5)$ are $1.034(1)$, $1.074(4)$, and $1.094(8)$ as $f_{\mathrm{w}}$ increases from $0.063$ to $0.13$ and $0.25$. At fixed $\beta_L=128$, increasing $f_{\mathrm{w}}$ from $0.063$ to $0.25$ gives a similar change from $1.03(1)$ to $1.11(3)$.

The effect of the spatial lines can be estimated by comparing $G_r$ with $G$. At $\Gamma_{\mathrm{ref}}t\simeq1$ and $r=8a$ the exponent $-\ln[G_r(t)G(0)/(G(t)G_r(0))]$ is $0.183(3)$, $0.088(5)$, and $0.041(4)$ at $(32,2)$, $(64,2)$, and $(128,2)$. The LO contributions from the spatial lines are $0.128$, $0.059$, and $0.019$. The small differences between the local and displaced correlators contrast with the much larger values $\chi_r\simeq3$, $3$, and $1.5$. If the source and field underwent the same color rotation, we would have $G_r/G=P_r$ and hence $\chi_r=0$.

The choice of source position affects the long-time decay more strongly than the time integral. For a source restricted to the even sublattice, $\chi_r$ can be $1.5$--$1.7$ times the prediction averaged over all sites. Evaluating the correlator on the sampled sites accounts for this enhancement without a fit. The faster color relaxation on even sites partly offsets the larger short-distance field there, so the corresponding shift in $\kappa_B(t)/\kappa_0$ is at most $0.05$ in the eight ensembles of Fig.~\ref{fig:hard}(a).

At $\beta_L=64$, the largest and smallest rates extracted from $\chi_r$ at $r=8a$ over $0.5\le\Gamma_{\mathrm{ref}}t\le1.5$ differ by a factor of $1.15$ as $a^2m_D^2$ varies from $0.5$ to $4$. The measured rates divided by the LO predictions for their respective sublattices range from $1.01$ to $1.06$. For $(128,2)$ and $(256,2)$ we also infer $G_0$ from $(GG_r/P_r)^{1/2}$ at $r=8a$ using subsamples of $40$ and $34$ trajectories, respectively. We average $tG_0$ and its LO prediction separately in bins of half-width $0.15$ in $\Gamma_{\mathrm{ref}}t$. Dividing the ratio of these averages at $1.5$ by that at $0.5$ gives $0.94(2)$ and $1.15(6)$, respectively. The magnetic correlation thus persists over the color relaxation time.

\emph{Sources on the two sublattices.} Figure~3(b) shows $G_{\mathrm{even}}(t)/G_{\mathrm{odd}}(t)$ measured on identical configurations at $s=2a^2$. At $a^2m_D^2=2$ the color relaxation rates on the two sublattices differ by a factor of about $3$. For $N_cg^2T/q_c=0.76$ and $0.48$, the reciprocal $G_{\mathrm{odd}}/G_{\mathrm{even}}$ reaches $7.2(3)$ and $7.5(5)$ at $\Gamma_{\mathrm{even}}t=3$ and agrees with LO within $3\%$ throughout. For $N_cg^2T/q_c=0.35$ and $0.19$ the agreement is within $3\%$ up to a ratio of $3$ and within $2.2$ standard deviations thereafter. Deviations reach $8\%$ at $a^2m_D^2=1$ and $4$.

For the $240$ matched pairs at $(64,0.5)$ we average each correlator in bins of half-width $0.12$ centered at $\Gamma_{\mathrm{even}}t=1$, $1.5$, and $2$. The ratios of these averages are $0.622(2)$, $0.491(4)$, and $0.385(8)$, compared with $0.643$, $0.525$, and $0.422$ at LO. For each pair we subtract the odd-site correlator times the LO ratio from the even-site correlator. The mean differences lie $13.1$, $7.9$, and $4.4$ jackknife standard errors below zero, respectively. At $\Gamma_{\mathrm{even}}t=3$ the ratio is $0.290(27)$, consistent with the LO value $0.271$. At $(128,0.5)$ it lies $3\%$ below LO at $\Gamma_{\mathrm{even}}t=1$ and agrees thereafter.

At $(64,0.5)$ the $3\%$--$9\%$ deficit in the ratio at intermediate times increases $-\ln(G_{\mathrm{even}}/G_{\mathrm{odd}})$ by $8\%$--$11\%$ relative to LO. Partial rotation of the field with the source would reduce the difference of decay rates and move the ratio toward unity. At $f_{\mathrm{w}}=0.126$ the discrepancy is comparable to that in $\chi_r$ and could reflect either subleading interactions or the estimated contribution of hard lattice gauge modes. Varying $f_{\mathrm{w}}$ at nearly fixed $N_cg^2T/q_c$ tests how strongly this estimate affects the integral.

\emph{Magnetic field after gradient flow.} The sublattice ratios cancel corrections common to the two sources. For the even sites alone at $s=2a^2$ and $1\le\Gamma_{\mathrm{even}}t\le3$, the ratio of the measured correlator to LO is $1.14$--$1.30$ at $(32,2)$, $1.04$--$1.16$ at $(64,2)$, $1.05$--$1.10$ at $(64,4)$, and $0.8$--$1.2$ at $(64,0.5)$ and $(64,1)$. Errors range from $0.01$ to $0.03$ through $\Gamma_{\mathrm{even}}t=2$ and reach $0.13$ later. Omitting the hard lattice gauge modes from the calculation raises the ratios by $1\%$--$12\%$. The spectral difference $\kappa_B-\kappa_B(\omega)$ at $\omega\sim\Gamma_A$ is sensitive to these times. At $N_cg^2T/q_c=0.4$--$0.8$ the deviation reaches $30\%$ in the late-time correlator but only $2\%$--$7\%$ in $\kappa_B$, which receives most of its weight at earlier times.

\subsection{Time dependence of the integral and the infrared cutoff}\label{sec:htlres}

The faster decay on even sites in Fig.~3(b) should reduce the time integral on those sites. At fixed magnetic spectrum the difference of the two continuum integrals cancels both the hard contribution and the common short-time part. For rates of order $g^2T$, (4) and (7) give the idealized shift in units of $\kappa_0$,
\begin{equation*}
\begin{gathered}
\frac13\int_0^\infty\!\frac{dt}{t}
\left(e^{-\Gamma_{\mathrm{odd}}t}-e^{-\Gamma_{\mathrm{even}}t}\right)
=\frac13\ln\frac{\Gamma_{\mathrm{even}}}{\Gamma_{\mathrm{odd}}} .
\end{gathered}
\end{equation*}
Because $q_c\propto\Gamma_A^{1/3}$ in (2), tripling the rate lowers the continuum integral by $(\kappa_0/3)\ln 3$. For the four ensembles at $a^2m_D^2=2$ this continuum estimate ranges from $0.36$ to $0.39$. For the comparison with data we use the discretized correlators of Sec.~\ref{sec:htllo} at the same volume, flow time, and integration time as the measurements. These predictions are smaller than the continuum shifts (Table~\ref{tab:pairs}). At $s=a^2$ the integral is larger on odd sites in all eight comparisons, with differences exceeding lattice LO by $5\%$--$22\%$.

\begin{table*}[ht]
\caption{Integral $\kappa_B(t)/\kappa_0$ at $t\simeq2.5/\Gamma_{\mathrm{ref}}$ of Table~\ref{tab:htl}. The LO lattice prediction combines the linear result and the estimated contribution from hard lattice gauge modes. Their contribution to the squared Debye mass divided by that of $W$ is $f_{\mathrm{w}}$. The excess is the simulation result minus the LO prediction. The scaled excess is this difference divided by $N_cg^2T/q_c$. Parentheses give statistical errors. The last two columns give $\kappa_B(t)/\kappa_0$ without color relaxation, first with zero magnetic mass and then with a single mass $1.3\,g^2T$ fitted to all ten ensembles.}\label{tab:waves}
\begin{ruledtabular}
\begin{tabular}{cccccccccccc}
\multicolumn{4}{c}{} & \multicolumn{3}{c}{Lattice prediction} & & \multicolumn{2}{c}{Excess} & \multicolumn{2}{c}{Without color relaxation}\\
$\beta_L$ & $a^2m_D^2$ & $N_cg^2T/q_c$ & $f_{\mathrm{w}}$ & linear & hard modes & LO & simulation & value & scaled & no mass & $1.3\,g^2T$\\
\hline
$32$ & $0.5$ & $1.33$ & $0.253$ & $2.411$ & $0.458$ & $2.869$ & $3.088(12)$ & $0.219$ & $0.165(9)$ & $3.422$ & $2.485$\\
$128$ & $0.125$ & $0.85$ & $0.253$ & $3.442$ & $0.622$ & $4.064$ & $4.21(2)$ & $0.145$ & $0.17(2)$ & $4.621$ & $4.104$\\
$64$ & $0.5$ & $0.80$ & $0.126$ & $2.660$ & $0.256$ & $2.917$ & $3.032(4)$ & $0.115$ & $0.144(5)$ & $3.527$ & $3.019$\\
$32$ & $2$ & $0.76$ & $0.063$ & $1.898$ & $0.100$ & $1.998$ & $2.131(2)$ & $0.132$ & $0.173(3)$ & $2.638$ & $2.152$\\
$64$ & $1$ & $0.61$ & $0.063$ & $2.389$ & $0.119$ & $2.508$ & $2.603(6)$ & $0.095$ & $0.154(10)$ & $3.160$ & $2.805$\\
$128$ & $0.5$ & $0.51$ & $0.063$ & $2.896$ & $0.138$ & $3.034$ & $3.086(8)$ & $0.051$ & $0.10(2)$ & $3.566$ & $3.328$\\
$64$ & $2$ & $0.48$ & $0.032$ & $2.138$ & $0.055$ & $2.193$ & $2.268(4)$ & $0.075$ & $0.155(9)$ & $2.814$ & $2.582$\\
$64$ & $4$ & $0.40$ & $0.016$ & $1.959$ & $0.025$ & $1.984$ & $2.029(3)$ & $0.045$ & $0.112(7)$ & $2.635$ & $2.454$\\
$128$ & $2$ & $0.35$ & $0.016$ & $2.435$ & $0.028$ & $2.463$ & $2.523(6)$ & $0.060$ & $0.17(2)$ & $2.901$ & $2.803$\\
$256$ & $2$ & $0.19$ & $0.008$ & $2.611$ & $0.016$ & $2.627$ & $2.662(13)$ & $0.035$ & $0.18(7)$ & $3.188$ & $3.150$\\
\end{tabular}
\end{ruledtabular}
\end{table*}

\begin{table}[ht]
\caption{Integral on odd sites minus that on even sites in units of $\kappa_0$. Each pair uses the same gauge configuration for both sources. We integrate to time $t$ at spatial gradient-flow time $s=a^2$. The continuum estimate is $\tfrac13\ln(\Gamma_{\mathrm{even}}/\Gamma_{\mathrm{odd}})$ for a fixed spectrum in infinite volume and at infinite time. Lattice LO includes the effects of finite volume, duration, and smearing. The last column gives the fractional excess of the measured difference over lattice LO.}\label{tab:pairs}
\begin{ruledtabular}
\begin{tabular}{ccccccccc}
$\beta_L$ & $a^2m_D^2$ & Pairs & $t/a$ & $\Gamma_{\mathrm{even}}/\Gamma_{\mathrm{odd}}$ & Continuum & Lattice LO & Simulation & Excess \\
\hline
$32$ & $2$ & $80$ & $190.8$ & $2.96$ & $0.362$ & $0.2394$ & $0.2923(31)$ & $22.1\%$\\
$64$ & $2$ & $44$ & $381.6$ & $3.11$ & $0.379$ & $0.2694$ & $0.2915(45)$ & $8.2\%$\\
$128$ & $2$ & $30$ & $769.5$ & $3.20$ & $0.388$ & $0.2838$ & $0.3211(68)$ & $13.2\%$\\
$256$ & $2$ & $30$ & $1534.5$ & $3.26$ & $0.394$ & $0.2832$ & $0.2977(70)$ & $5.1\%$\\
$64$ & $0.5$ & $240$ & $391.5$ & $1.80$ & $0.196$ & $0.1704$ & $0.1967(18)$ & $15.4\%$\\
$64$ & $1$ & $40$ & $391.5$ & $2.37$ & $0.288$ & $0.2371$ & $0.2679(44)$ & $13.0\%$\\
$64$ & $4$ & $30$ & $432.0$ & $3.88$ & $0.452$ & $0.2991$ & $0.3183(40)$ & $6.4\%$\\
$128$ & $0.5$ & $40$ & $769.5$ & $1.89$ & $0.212$ & $0.1786$ & $0.1973(35)$ & $10.5\%$\\
\end{tabular}
\end{ruledtabular}
\end{table}

Table~\ref{tab:pairs} includes $534$ pairs in eight ensembles. We estimate errors within each independent sample by a jackknife that omits one pair at a time. At $(32,2)$ and $(64,2)$ we combine two samples with weights proportional to their pair counts and add the weighted errors in quadrature.

\emph{Saturation of the time integral.} To study the approach to the plateau in Fig.~3(c), we return to the unsmeared correlator. The lowest nonzero wave numbers range from $0.50\,q_c$ to $0.76\,q_c$, leaving few momentum shells below $q_c$. We integrate the LO correlator in the same volume and up to the same time as in each simulation. Between the samples nearest $\Gamma_{\mathrm{ref}}t=1.25$ and $2.5$ in Table~\ref{tab:htl}, $\kappa_B(t)/\kappa_0$ increases by $0.013$--$0.056$, compared with $0.12$--$0.22$ when color relaxation is omitted. The largest discrepancy in this increment is $0.030(15)$ at $(128,0.125)$, with all other discrepancies below $0.011$.

The full integral retains the early-time contributions that cancel in the late-time increment. To quantify their effect, we maximize $|\kappa_B(t)-\kappa_B^{\mathrm{LO}}(t)|/\kappa_0$ in each ensemble over the sampled times with $0.4\le\Gamma_{\mathrm{ref}}t\le2.5$, using the site-dependent LO correlators of Sec.~\ref{sec:htllo}. The jackknife error follows by repeating the maximization with each trajectory omitted in turn.

The largest deviation occurs at $(128,0.125)$ and $\Gamma_{\mathrm{ref}}t=0.550$, where $\kappa_B(t)/\kappa_0=4.067(7)$ compared with $3.792$ at LO. This excess of $0.275(7)$, or $7.3\%$ of the prediction, falls to $0.145$ by the last sample at $\Gamma_{\mathrm{ref}}t=2.449$. At $(32,0.5)$, $(128,2)$, and $(256,2)$ the maxima are $0.255(9)$, $0.062(6)$, and $0.040(11)$, respectively. For the four ensembles with $N_cg^2T/q_c\le0.5$, the final excess is $6\%$--$14\%$ of the increase obtained by omitting color relaxation.

\emph{Hard lattice gauge modes.} At $\Gamma_{\mathrm{ref}}t\simeq2.5$, the excess of $\kappa_B(t)/\kappa_0$ over LO is $0.10$--$0.18$ times $N_cg^2T/q_c$ (Table~\ref{tab:waves}). The estimated contribution of hard lattice gauge modes exceeds the excess in five ensembles. Varying $am_D$ at fixed $\beta_Lam_D$ keeps $N_cg^2T/q_c$ nearly constant while $f_{\mathrm{w}}\propto1/(am_D)$. At $(32,2)$, $(64,0.5)$, and $(128,0.125)$, for instance, $f_{\mathrm{w}}$ increases from $0.063$ to $0.126$ and $0.253$. The estimated hard contribution grows from $0.100$ to $0.256$ and $0.622$, whereas the scaled excess is $0.173(3)$, $0.144(5)$, and $0.17(2)$, respectively. The smallest scaled excess, $0.10(2)$, occurs at $(128,0.5)$.

Fitting the excess to a constant times $N_cg^2T/q_c$ with statistical errors alone gives $\chi^2=96$ for nine degrees of freedom. To test sensitivity to a coefficient that varies across ensembles through logarithms of $m_D/q_c$ or lattice corrections of order $g^2Ta$, we add an assumed independent uncertainty of $0.02\,\kappa_0$ per ensemble in quadrature to the statistical error. With this additional uncertainty, at most $1\%$ of the measured integral, the fitted coefficient is $0.157(10)$, with $\chi^2=3.7$ for nine degrees of freedom. Allowing a second term proportional to $f_{\mathrm{w}}$ gives coefficients $0.15(2)$ and $0.08(15)$ for $N_cg^2T/q_c$ and $f_{\mathrm{w}}$, respectively. At $f_{\mathrm{w}}=0.25$ this second term amounts to $0.02\pm0.04$ in units of $\kappa_0$. Doubling the assumed uncertainty raises the error on this estimate to $0.065$.

\emph{A static magnetic mass.} The last two columns of Table~\ref{tab:waves} omit color relaxation and use either a massless magnetic propagator or a static mass $c\,g^2T$. We obtain the mass dependence by summing the Landau-damped modes in each box. At $c=0.4$, $0.8$, and $1.5$, the resulting shifts in $\kappa_B(t)/\kappa_0$ agree with the full linear calculation within $0.05$. For the same assumed uncertainty of $0.02\,\kappa_0$, fitting a single $c$ to all ten ensembles gives $\chi^2=2171$ for nine degrees of freedom at $c=1.30$, the value used in Fig.~3(d). Including a free correction proportional to $N_cg^2T/q_c$ moves the minimum to $c\simeq6.1$ and gives $\chi^2=330$ for eight degrees of freedom. Doubling the assumed uncertainty gives $\chi^2=628$ and $108$ for these two fits, respectively, and $1.0$ for color relaxation with the linear correction.

Fitting each ensemble separately shows why a single mass fails. The required mass grows from $0.6\,g^2T$ at $(32,0.5)$ to $5.8\,g^2T$ at $(256,2)$, yet remains between $0.41\,q_c$ and $0.57\,q_c$ across the ten ensembles.

The lowest nonzero momentum $2\pi/L_{\mathrm{box}}$ is $1.05\,g^2T$ at $(32,0.5)$ and $1.6$--$7.2$ times $g^2T$ in the other boxes. For $q\lesssim g^2T$, we therefore rely on~\eqref{eq:bound} and magnetostatic power counting. The simulations probe the dependence of the cutoff on $m_D$ and $g^2T$ near $q_c$, and the two sublattices isolate its dependence on the color relaxation rate of the static source at fixed gauge history.

\bibliography{refs}